\documentclass[sigconf,nonacm]{acmart}
\usepackage{booktabs}
\usepackage{tabularx}
\usepackage{array}
\usepackage{xcolor}
\usepackage{colortbl}

\newcolumntype{L}[1]{>{\raggedright\arraybackslash}p{#1}}
\newcolumntype{C}[1]{>{\centering\arraybackslash}p{#1}}

\newcommand{\lightrule}{\arrayrulecolor{black!20}\midrule[0.1pt]\arrayrulecolor{black}}

\AtBeginDocument{%
  }

\setcopyright{acmlicensed}
\copyrightyear{2018}
\acmYear{2018}
\acmDOI{XXXXXXX.XXXXXXX}
\acmConference[Conference acronym 'XX]{Make sure to enter the correct
  conference title from your rights confirmation email}{June 03--05,
  2018}{Woodstock, NY}
\acmISBN{978-1-4503-XXXX-X/2018/06}

\begin{document}

\title[A Longitudinal Study of LLM-Supported Entrepreneurial Decision Making During E-Commerce Launch]{Co-Founding with AI: A Longitudinal Study of LLM-Supported Entrepreneurial Decision Making During E-Commerce Launch}

\author{Po-Ming Law}
\affiliation{%
  \institution{Adaptive Machines, Inc}
  \city{San Francisco}
  \state{California}
  \country{USA}}
\email{terrance@adaptivemachines.ai}

\author{Junze Li}
\affiliation{%
  \institution{The Hong Kong University of Science and Technology}
  \city{Hong Kong}
  \country{China}}
\email{junze.li@connect.ust.hk}

\author{Weizhi Li}
\affiliation{%
  \institution{Adaptive Machines, Inc}
  \city{San Francisco}
  \state{California}
  \country{USA}}
\email{weizhi@adaptivemachines.ai}

\author{Arpit Narechania}
\affiliation{%
  \institution{The Hong Kong University of Science and Technology}
  \city{Hong Kong}
  \country{China}}
\email{arpit@ust.hk}

\renewcommand{\shortauthors}{Law et al.}

\begin{abstract}
Large language models are becoming ongoing partners in entrepreneurial work, yet little is known about how entrepreneurs make decisions with them over time. We conducted a 90-day diary study with 15 experienced e-commerce entrepreneurs who launched new e-commerce ventures with an AI co-founder. Our findings characterize the decisions entrepreneurs made, the resources that informed those decisions, when they retained or delegated decision authority, and how decision-making work was divided between entrepreneur and AI. Building on these findings, we identify challenges in automating entrepreneurial decision making, including physical understanding, social capital and participation, missing context, and risks involving reputation, money, and personal values. We propose a design space of autonomous e-commerce systems along two dimensions: degree of automation and business focus. The design space highlights challenges and research opportunities across founder-focused vs product-focused ventures, and across autonomous vs assisted systems.
\end{abstract}



\begin{teaserfigure}
 \includegraphics[width=\textwidth]{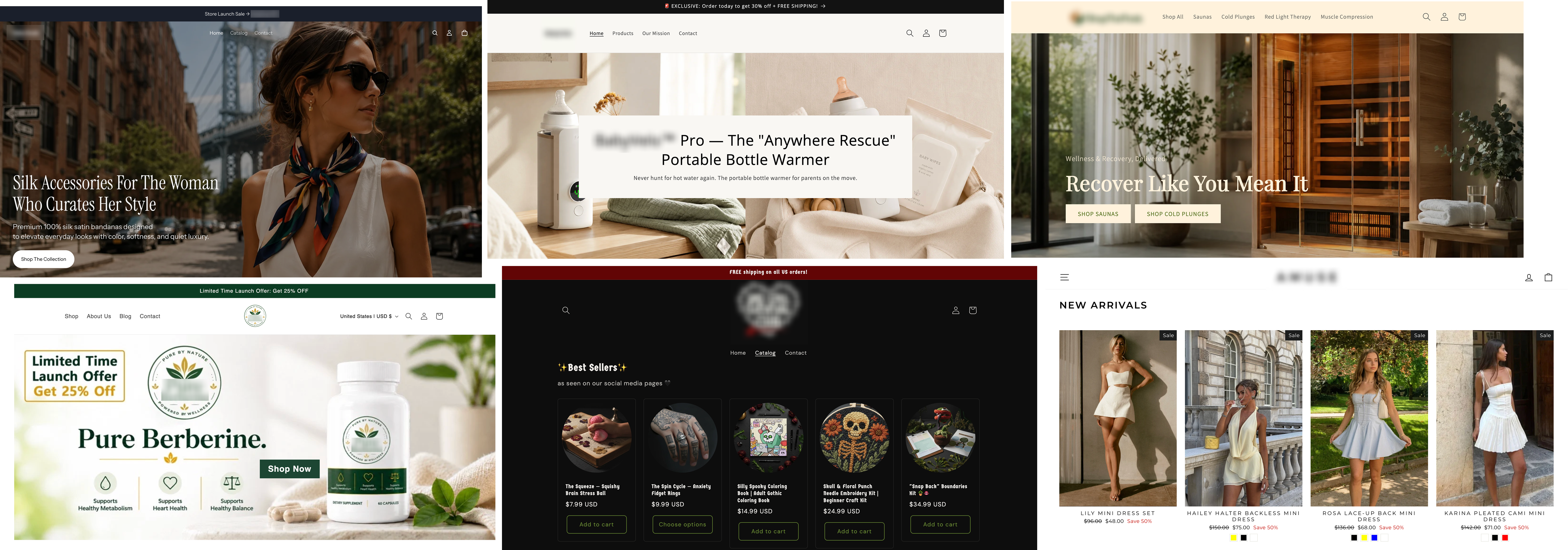}
  \caption{Example e-commerce ventures launched by participants during the 90-day diary study. We blur store names to protect participants' identities. P14 launched a luxury silk-bandana brand (top left). P13 sold baby bottle warmers to parents on the go (top middle). P12 curated high-ticket home wellness equipment, including saunas and cold plunges (top right). P5 sold berberine supplements for weight loss (bottom left). P8 combined mental-health self-regulation tools, craft kits, and digital worksheets for Gen Z consumers (bottom middle). P7 launched a store selling women's dresses and accessories (bottom right).}
  \Description{A two-by-three collage of screenshots from six participant-created e-commerce storefronts. The top row shows stores for luxury silk bandanas, portable baby bottle warmers, and high-ticket home wellness equipment such as saunas and cold plunges. The bottom row shows stores for berberine supplements, mental-health and craft products for Gen Z, and women's dresses and accessories. Store names are blurred.}
  \label{fig:teaser}
\end{teaserfigure}

\maketitle

\section{Introduction}

E-commerce presents substantial opportunities for entrepreneurs. In the United States, retail e-commerce sales reached \$326.7 billion in the first quarter of 2026 and accounted for 16.9\% of total retail sales~\cite{uscensus_ecommerce_2026}. Launching an e-commerce venture requires navigating a series of decisions: identifying products worth selling, finding a supplier to provide the product, acquiring customers through diverse marketing channels, evaluating performance metrics, and deciding whether to sustain or dissolve the business.

E-commerce entrepreneurs have increasingly used AI tools when making these decisions. A 2025 Shopify survey found that 75\% of established merchants reported using AI tools~\cite{shopify_ai_trends_2025}. Entrepreneurs could repeatedly discuss the same venture with a chatbot so that the chatbot accumulates context about the business. In the same thread, they can brainstorm products, perform market research, troubleshoot a storefront, and seek advice. With Projects in ChatGPT~\cite{openai_chatgpt_projects} and Claude~\cite{anthropic_claude_projects}, entrepreneurs can keep related conversations, files, and instructions in a workspace so later conversations can draw on an evolving body of business context. As the chatbot develops context about the business, it becomes an ongoing conversational partner involved in different decisions rather than a tool invoked for isolated tasks.

Researchers have conducted longitudinal studies about LLM usage (e.g.,~\cite{more_than_decision_support}), entrepreneurship (e.g.,~\cite{en_planning}), and decision making (e.g.,~\cite{beyond_assumption}). Yet, little is known about the intersection---the process through which entrepreneurs make decisions with a chatbot. We aim to investigate LLM-supported entrepreneurial decision-making when launching an e-commerce venture. What decisions are made during the launch? What informs the decisions? When do entrepreneurs retain the decision authority? And when do they delegate the decisions to the chatbot? How do entrepreneurs divide decision-making work between themselves and the chatbot?

Answering these questions becomes increasingly important as e-commerce AI systems move from simply providing advice to performing long-running actions autonomously. Polsia~\cite{polsia}, for example, exemplifies this push toward autonomous e-commerce. Upon account creation, Polsia can independently plan company roadmaps, ship software, reach out to customers, produce ad creatives, and run advertising. It performs these actions autonomously on a regular schedule without waiting for user prompts or approval. Polsia has raised \$30 million~\cite{polsia_funding_2026} but has received poor reviews that illustrate skepticism toward autonomous e-commerce~\cite{trustpilot_polsia}: \textit{``This site is a steaming pile of hot garbage,''} and \textit{``Hell, the name Polsia is AI SLOP backwards.''}

Understanding what decisions are made during e-commerce venture launches and how entrepreneurs make these decisions with a chatbot could help identify remaining challenges to realizing fully autonomous e-commerce. For example, entrepreneurs selling silk bandanas might order a sample, touch and feel the silk, and decide whether to sell the product based on its quality. Assessing information about materials and the physical world remains a limitation for LLMs. Entrepreneurs might decide to sell a product based on an established relationship with a supplier. Cultivating social relationships in human society presents another hurdle for autonomous AI agents.

Thus, we conducted a 90-day diary study during which 15 experienced entrepreneurs launched new e-commerce ventures alongside a chatbot co-founder called Mira. Five themes emerged from the analysis of participants' conversations, reflection logs, and exit interviews: what decisions are made, what informs the decisions, when entrepreneurs retain the decision authority, when they delegate the decision authority, and how entrepreneurs divide decision-making work between themselves and the chatbot.

Grounded in the findings, we discuss a design space of autonomous e-commerce systems that identifies challenges and research opportunities when building such systems. This design space has two dimensions: degree of automation (assisted vs. autonomous) and focus of business (founder-focused vs. product-focused). Drawing on this design space, we argue that to build an e-commerce system that can run a business autonomously, the AI agent needs to gain material and physical understanding (e.g., assessing the tactile quality of silk). It will also face challenges when developing social capital in human society (e.g., cultivating interpersonal trust with a supplier to source a unique product).

The design space also outlines implications for designing e-commerce agents that are assisted rather than autonomous. These assisted agents (e.g.,~\cite{runcommerce, runnerai, storeclaw, sellerai, genstore}) perform long-running tasks when users explicitly instruct them to (e.g., by prompting or setting up scheduled tasks). Design challenges center on context (i.e., entrepreneurs need to provide context such as what happened outside of the chat interface so the LLM can make informed decisions) and guardrails (i.e., the LLM needs to evaluate potential risks when acting on a decision based on the focus of the business and seek approval for risky operations). We make these contributions to HCI:

\begin{enumerate}
\item One of the first longitudinal studies of LLM-supported entrepreneurial decision-making during an e-commerce venture launch.
\item Findings from the study that cover five themes surrounding what decisions are made and how entrepreneurs make these decisions with a chatbot co-founder.
\item A design space of autonomous e-commerce systems that identifies challenges and research opportunities when building such systems.
\end{enumerate}

\section{Related Work}

Here, we review qualitative research on LLM use, nascent entrepreneurship, and decision making, as well as theories of entrepreneurial decision making.

\subsection{Longitudinal Studies of LLM Use}

Longitudinal HCI studies have examined LLM adoption across work productivity~\cite{oops, machine_as_good_as_me, dear_diary, prolonged_llm}, healthcare~\cite{more_than_decision_support}, interpersonal communication~\cite{text_to_self}, social media~\cite{not_just_novelty}, writing~\cite{rambler}, self-care~\cite{self_care}, and music recommendations~\cite{music_recom}. Such studies illuminate how events and relationships with AI evolve over time. Cao et al.~\cite{more_than_decision_support}'s four-week diary study, for example, examined LLMs' behavioral, informational, emotional, and cognitive roles throughout patients' healthcare-seeking journeys. Similarly, in a two-week diary study, Kobiella et al.~\cite{prolonged_llm} observed that prolonged LLM use increased users’ perceived accomplishment.

Our work extends this literature by studying how entrepreneurs use a chatbot to co-found an e-commerce business over 90 days, observing decisions ranging from opportunity identification (e.g., considering what product to sell) to validation (e.g., assessing whether to shut down the business).

\subsection{Longitudinal Studies of Nascent Entrepreneurship}

Entrepreneurship research has long followed nascent entrepreneurs (i.e., people who have plans to build a startup) through repeated face-to-face interviews and phone calls (e.g.,~\cite{complexity_dynamics, wear_off, university_spin_off, legitimating_first, novice_serial_para, en_planning, new_firm_gestation}). For example, Honig and Samuelsson~\cite{en_planning} investigated the impact of planning on the performance of entrepreneurship. They made phone calls to identify people creating a startup, asked about profits and whether they had a business plan during these calls, and found that business planning did not help business performance.

National and state surveys have also measured start-up activities at a population level (e.g.,~\cite{survey1, survey2, survey3}), typically through random selection of households, initial phone interviews to identify nascent entrepreneurs, and follow-up interviews at regular intervals. Such surveys provided data for subsequent analysis that revealed entrepreneurs' behaviors (e.g.,~\cite{event_sequences, temporal_patterns}).

Longitudinal research in entrepreneurship has primarily used periodic interviews, surveys, or secondary panel data to characterize activities and eventual venture outcomes. We move to a finer interactional level by collecting conversations, reflection logs, and exit interview videos as 15 entrepreneurs launched ventures with a chatbot.

\subsection{Qualitative Studies of Decision Making}

Beyond the HCI community, sociologists and organizational scholars have conducted qualitative studies on decision making in daily life~\cite{social_recommendations, work_life_conflict, intuitive_and_good, trip_planner} and at work~\cite{presenteeism, meeting}. They have studied decision-making processes in fields such as healthcare~\cite{ambulance, icu, urgent_care, dementia}, humanitarian~\cite{beyond_assumption}, oil and gas~\cite{oil_and_gas}, fire and rescue~\cite{fire}, and law~\cite{lawyer}.

These studies characterize what decisions are made and how people make these decisions. Campbell and Knox-Clarke~\cite{beyond_assumption}, for example, observed what decisions are made by humanitarians and found three main decision-making approaches: naturalistic, analytical, and procedural.

We contribute to an understanding of what decisions are made and how entrepreneurs make these decisions when they co-found a business with a chatbot. Regarding how entrepreneurs make decisions, we unpack what informs the decisions, when entrepreneurs retain or delegate decision authority, and how entrepreneurs divide decision-making work between themselves and a chatbot.

\subsection{Entrepreneurial Decision-Making Theories}

Entrepreneurial decision-making theories often model the decision-making process of entrepreneurs (e.g.,~\cite{research_agenda, new_conceptual, effectuation1, opportunity_for_me, ignorance_doubt}). Sarasvathy~\cite{effectuation1} proposed to model decisions based on "effectuation," where entrepreneurs take a set of means as given and focus on selecting between possible effects that can be created with that set of means. McMullen and Shepherd~\cite{two_stages} modeled entrepreneurial action as a two-stage process: entrepreneurs first assess whether an environmental change creates an opportunity in the marketplace, and then whether that opportunity is one they should pursue themselves.

Other researchers have conducted empirical studies to draw conclusions about how entrepreneurs make decisions and how to make effective decisions (e.g.,~\cite{effectuation2, science, rule_based_decisions, deciding_to_persist, manager_en_diff, online_community}). For example, Camuffo et al.~\cite{science} found from a randomized control trial that entrepreneurs who adopted a scientific approach (formulating clear hypotheses and conducting rigorous market tests) achieved higher revenue and pivoted more effectively. 

We contribute to this body of theory by introducing the AI co-founder as a novel variable in the entrepreneurial process. We outline the decisions made and how entrepreneurs make these decisions when they co-found an e-commerce business with a chatbot.

\section{Study Design}

To explore LLM-supported entrepreneurial decision-making when launching e-commerce ventures, we conducted a 90-day diary study with 15 experienced e-commerce operators. Participants collaborated with an AI co-founder, Mira, to launch new e-commerce ventures. On active work days, participants had conversations with Mira as they worked on their stores. After an active day, they completed a reflection log. After the 90 days, we conducted semi-structured interviews to capture a holistic understanding of their experiences.

The first author was affiliated with an AI e-commerce startup during the study. An independent Institutional Review Board (IRB) approved the protocol.

\subsection{Pilot Study}

To determine an appropriate duration for the main study, the first author conducted a pilot study in February 2026 by launching an e-commerce business from scratch with the support of an LLM. He had no prior experience building an e-commerce business. He used Claude Code in an empty project directory on this laptop. Claude Code suggested focusing on at-home wellness products and using dropshipping as the fulfillment model.

\begin{figure}[h]
    \centering
    \includegraphics[width=\columnwidth]{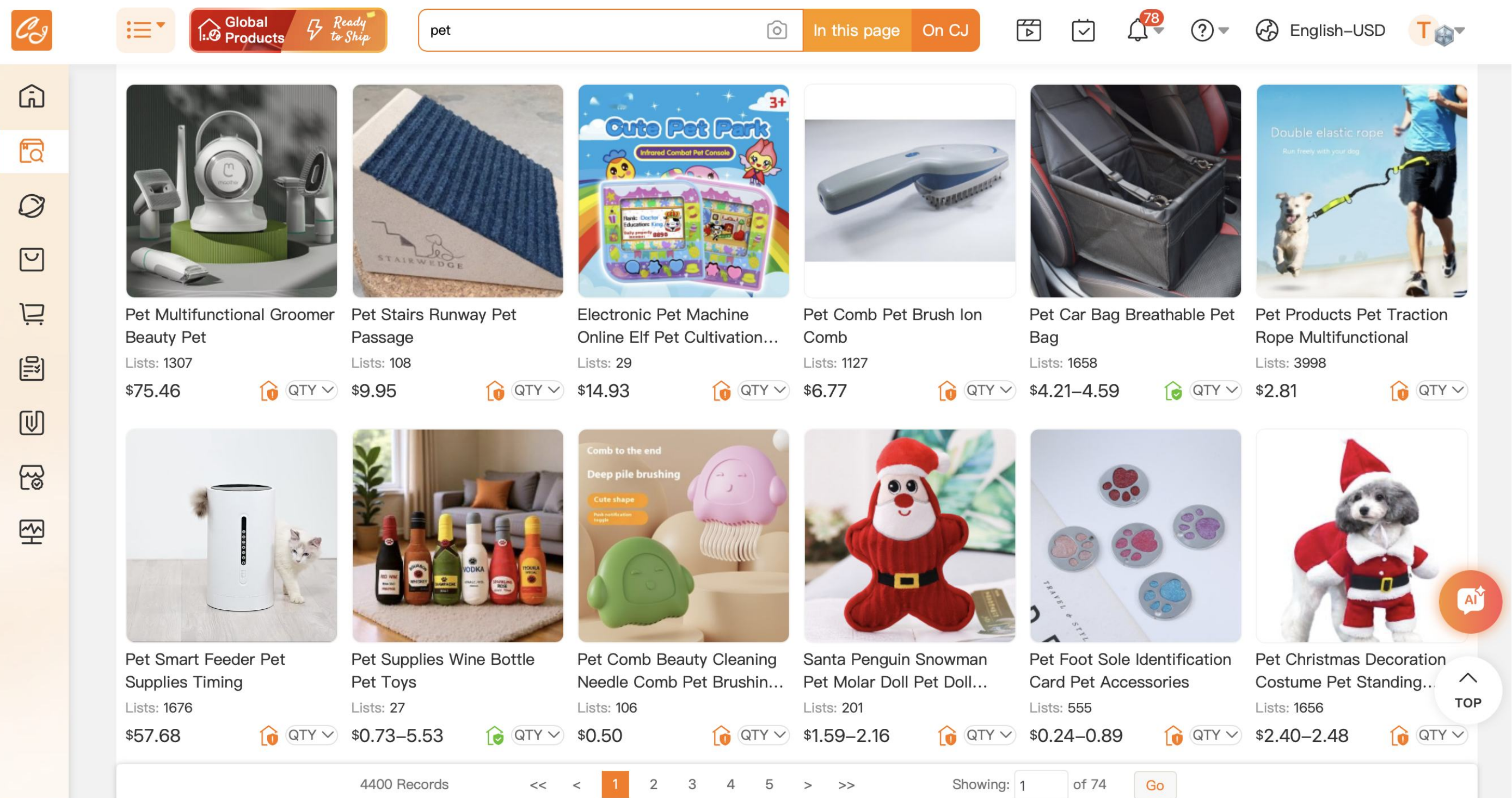}
    \caption{A product catalog from a dropshipping platform retrieved using the keyword ``pet.'' Merchants can import any products from this catalog and start selling.}
    \Description{Screenshot of a dropshipping platform showing a catalog of products returned by a search for ``pet.'' Multiple pet-related products are presented as items that a merchant can select and import into an e-commerce storefront.}
    \label{cj}
\end{figure}

In a dropshipping model, merchants sell products without holding or shipping inventory themselves. A dropshipping platform provides a catalog of products from suppliers (Figure~\ref{cj}). Merchants select products from the catalog and import them into their storefront. When a customer places an order, the merchant purchases the corresponding product from the dropshipping platform. The supplier then ships the product directly to the customer, so the product does not pass through the merchant.

\begin{figure}[h]
    \centering
    \includegraphics[width=\columnwidth]{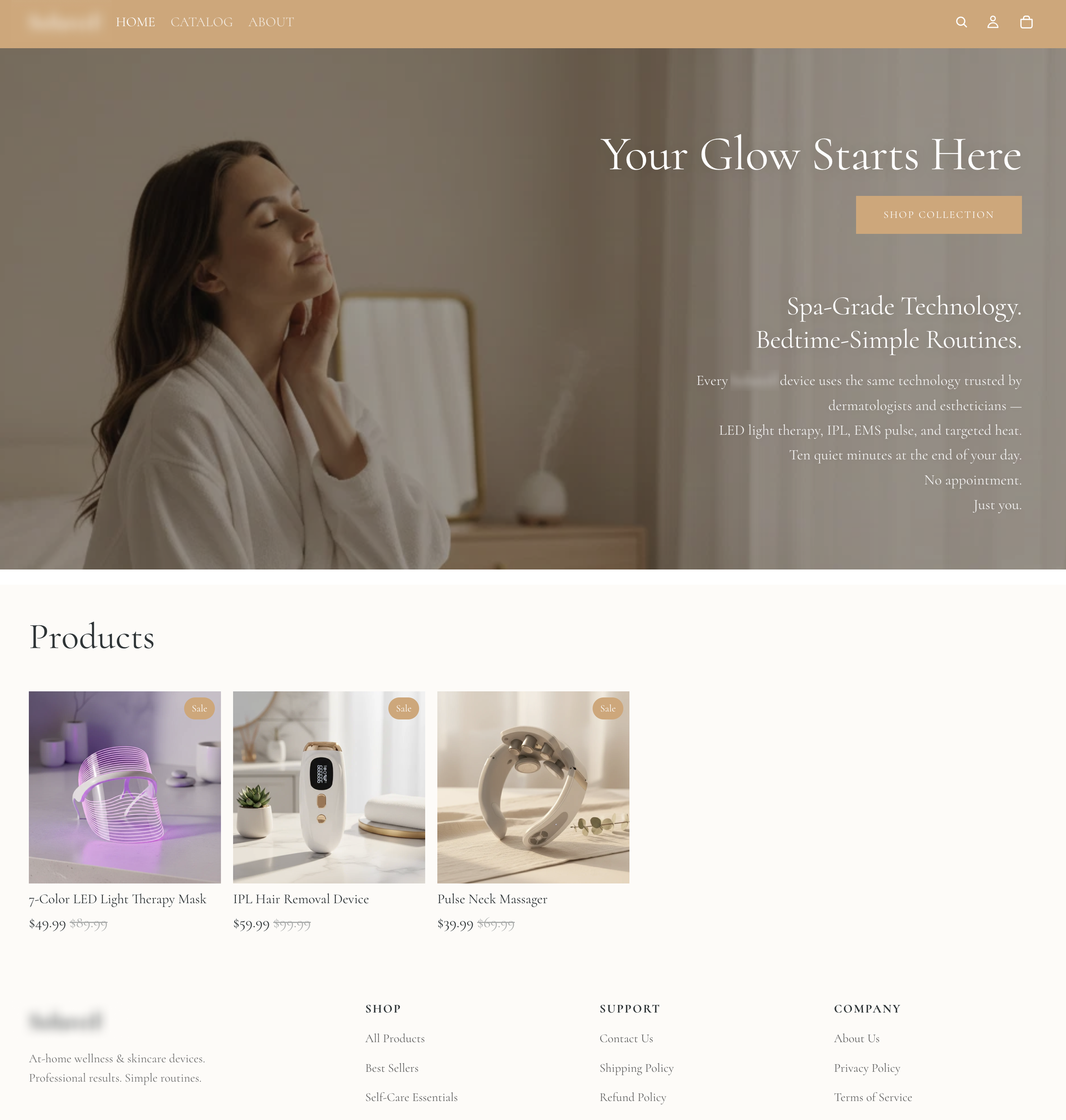}
    \caption{Shopify store launched by the first author during the pilot study. The top image shows the hero banner of the site while the bottom image shows the product catalog page. The store sells an LED light therapy mask, a hair removal device, and a neck massager (bottom).}
    \Description{Two vertically arranged screenshots of the Shopify storefront created during the pilot study. The upper screenshot shows the store's homepage hero banner. The lower screenshot shows a product catalog containing an LED light therapy mask, a hair-removal device, and a neck massager.}
    \label{pilot}
\end{figure}

For 30 consecutive days, the author chatted with Claude Code while working on the business. Following its instructions, he built a Shopify storefront selling three wellness products (Figure~\ref{pilot}), created AI-generated user-generated-content (UGC) video ads, maintained a presence on TikTok, Instagram, and Pinterest, and ran paid ads on Meta. The store received four customer orders during the 30-day period.

The pilot suggested that roughly one month of active effort was sufficient for a novice to progress from product selection through storefront creation, marketing, and initial market feedback. We therefore set 28 ``active days'' as the target milestone for participants. From the pilot, we also learnt that e-commerce operations frequently involve waiting. For example, product samples could take two to three weeks to arrive if the suppliers are in China. We therefore gave participants a 90-day window in which to choose their 28 active days.

The pilot also informed how Mira maintained business context. As the author's interactions with Claude Code accumulated, keeping the entire venture history in a single chat thread became unwieldy. He instead stored important information about the venture in Markdown files and started new conversations when necessary. We incorporated a similar mechanism into Mira, using Markdown files to store past conversational context.

Finally, the pilot motivated recruiting participants with prior e-commerce experience. As a novice, the first author mostly followed Claude Code's instructions. Our goal, however, was to understand not only what an LLM contributes to entrepreneurial decisions, but also what entrepreneurs contribute and when they reject AI recommendations.

\subsection{Participants}

We recruited participants through Upwork and an internal mailing list of users from the first author's AI e-commerce startup. We limited the study to e-commerce operators in the US or Canada who had at least 1 year of experience in e-commerce and who were interested in creating a new e-commerce business.

Recruitment yielded 17 participants. While the target workload was 28 active days, we did not strictly require participants to complete all 28 logs within the 90-day window. We invited participants to the exit interview if they had established a storefront and completed more than 10 active days. Two participants did not meet these requirements by day 90 and were considered withdrawn.

We only analyzed the conversations, reflection logs, and interview data from the remaining 15 participants (6 female, 9 male). All 15 participants had owned e-commerce businesses, operating either standalone storefronts (e.g., Shopify) or marketplace shops (e.g., Amazon and Etsy). Their e-commerce experience ranged between 1 year and more than 20 years (see Table~\ref{tab:participant_demographics}).

To motivate participants to chat with Mira and fill out reflection logs, we compensated participants based on the number of active days they completed (a day was deemed complete once a participant finished the reflection log after chatting with Mira). Participants received \$100 after onboarding, \$200 after each seven active days, and \$100 for the exit interview, for a maximum research compensation of \$1,000. If a participant did not complete all 28 days within the 90-day window, we compensated them through the next seven-day milestone they had entered.

On top of the research compensation of \$1,000, we provided each participant with a virtual payment card with a budget of \$600 for business-related expenses, such as domains, product samples, and advertising. We provided this budget so participants did not need to risk their own money to take part in the study.

\subsection{Research Probe}

\begin{figure}[h]
    \centering
    \includegraphics[width=\columnwidth]{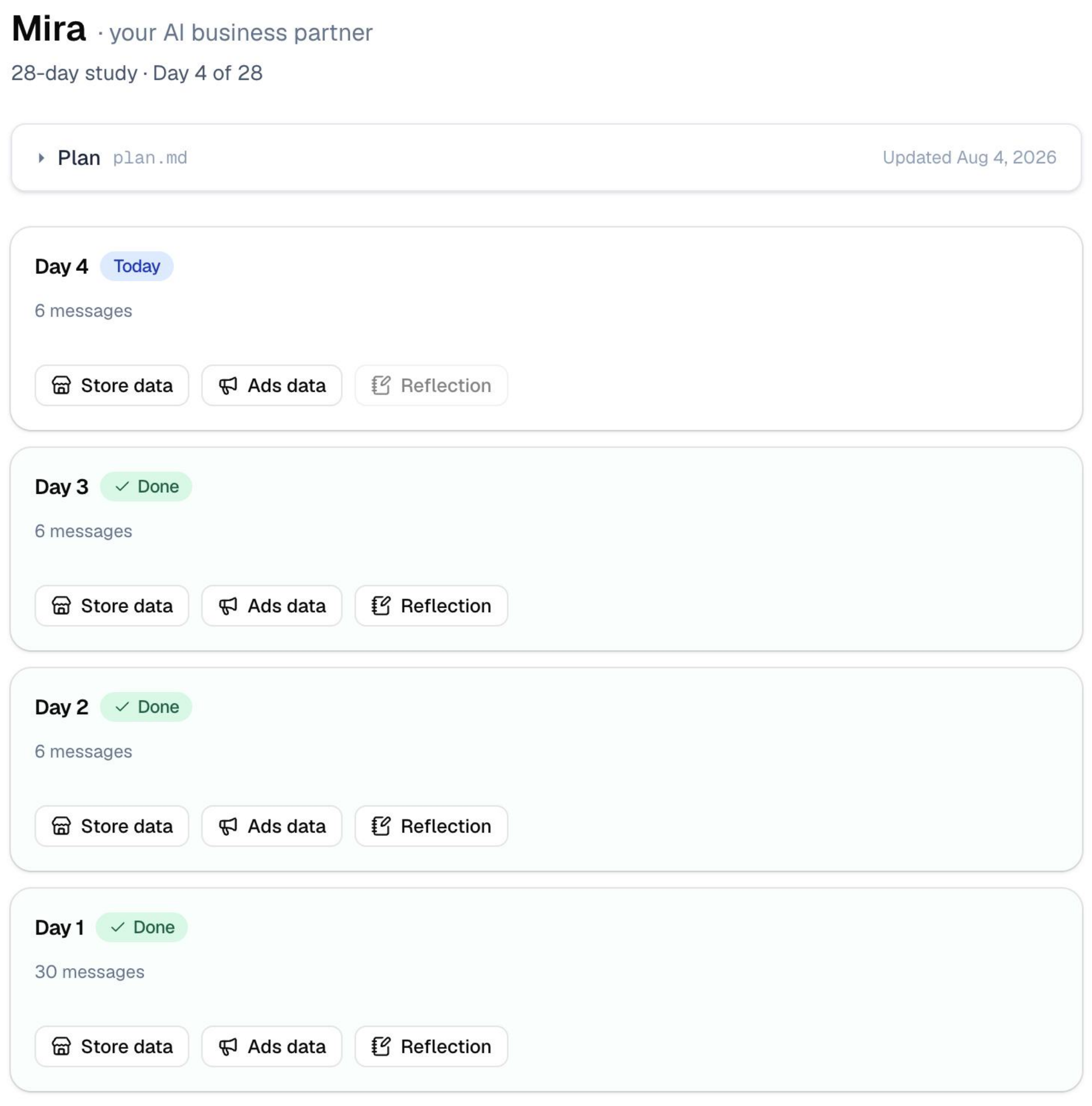}
    \caption{Mira's index page. Users can select a completed day to see old conversations and reflection logs. They can select the current active day to continue chatting with Mira.}
    \Description{Screenshot of Mira's index page for the longitudinal study. The interface lists active study days and distinguishes completed days from the current day. Completed days can be opened to review previous conversations and reflection logs, while the current day can be selected to continue chatting with Mira.}
    \label{index}
\end{figure}

Participants chatted with an AI co-founder, Mira, on the days they worked on their ventures. Mira has an index page that displays the completed days and the current day (Figure~\ref{index}).

Mira is powered by Gemini 3.1 Flash. It offers several features: it persists business context across days using Markdown files, supports web search and uploads, proactively asks for decision justifications, and has an interface for entering reflection logs.

\subsubsection{Persistent Business Context}

During the pilot, the first author needed to start new conversations and stored context from previous conversations in Markdown files. Similarly, Mira uses Markdown files to preserve business- and participant-specific context. For each participant, Mira keeps an overall Markdown file for the business plan and a summary Markdown file for each day that summarizes what happened that day. When users submit the reflection log at the end of a day, Mira updates the overall Markdown file and generates a summary Markdown file for the day. While a new active day begins with an empty conversational context, Mira reads the existing Markdown files to recover what had happened previously.

\subsubsection{Web Search and Uploads}

\begin{figure}[h]
    \centering
    \includegraphics[width=\columnwidth]{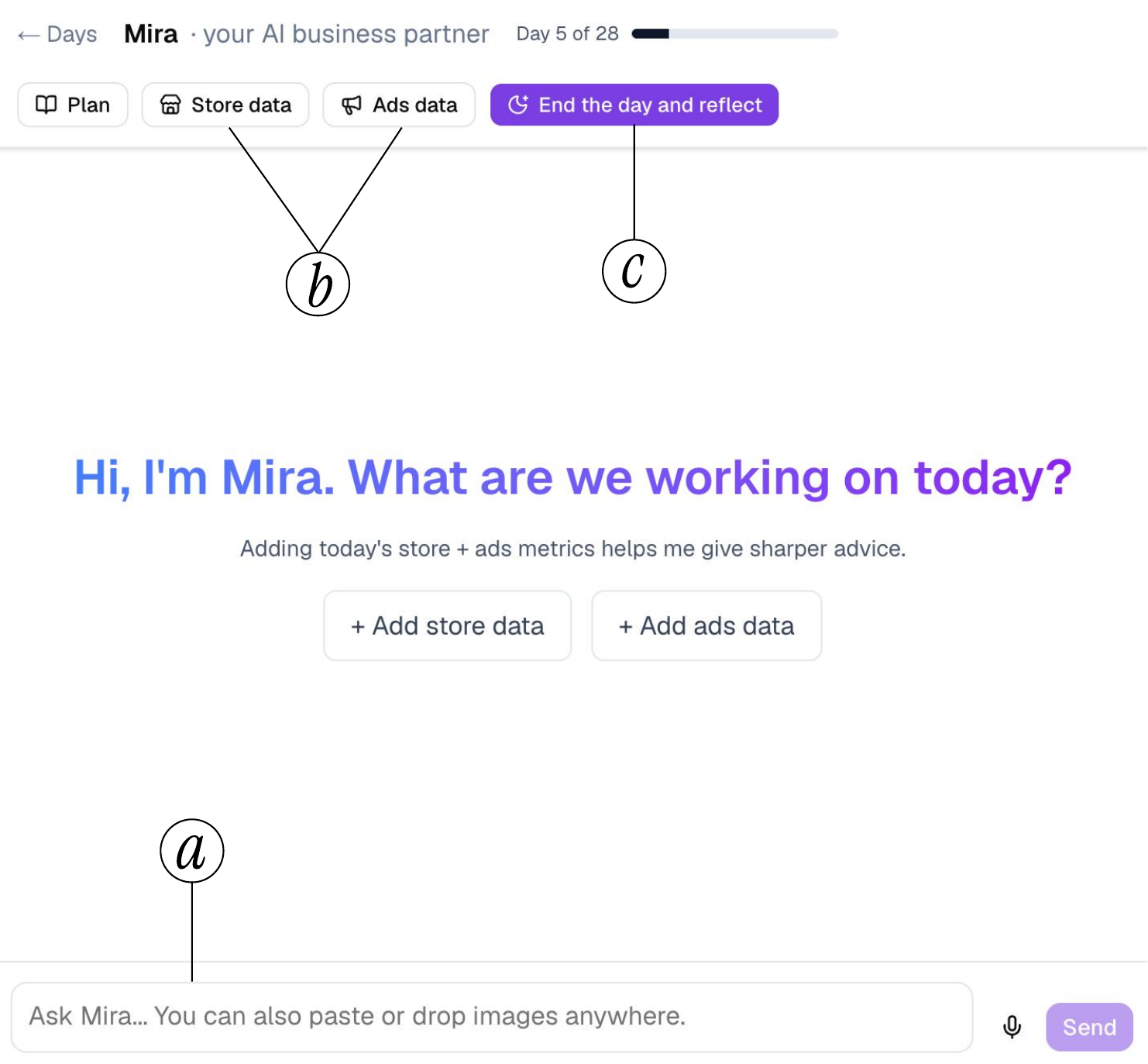}
    \caption{Mira's chat interface. Users can drag and drop images to the input area to upload images (a). Mira has a dedicated interface for uploading store and advertising metrics (b). This allowed users to bring information from outside the chatbot (e.g., screenshots from a storefront or performance information from an advertising platform) into the conversations. At the end of an active day, users can click on the ``End the day and reflect'' button to complete the reflection log (c). The button becomes active only after users have at least three conversation turns with Mira. This ensured that participants actually talked to Mira before ending a day.}
    \Description{Three labeled screenshots of Mira's chat interface. Panel a shows the chat input area where participants can drag and drop images. Panel b shows an interface for providing store and advertising metrics to Mira. Panel c shows the ``End the day and reflect'' button used to open the daily reflection log.}
    \label{chat}
\end{figure}

Mira could search the web to research products, competitors, and market trends. Participants could upload images to the conversation (Figure~\ref{chat}a) and provide store and advertising metrics (Figure~\ref{chat}b).

\subsubsection{Proactively Asking for Justifications}

\begin{figure}[h]
    \centering
    \includegraphics[width=\columnwidth]{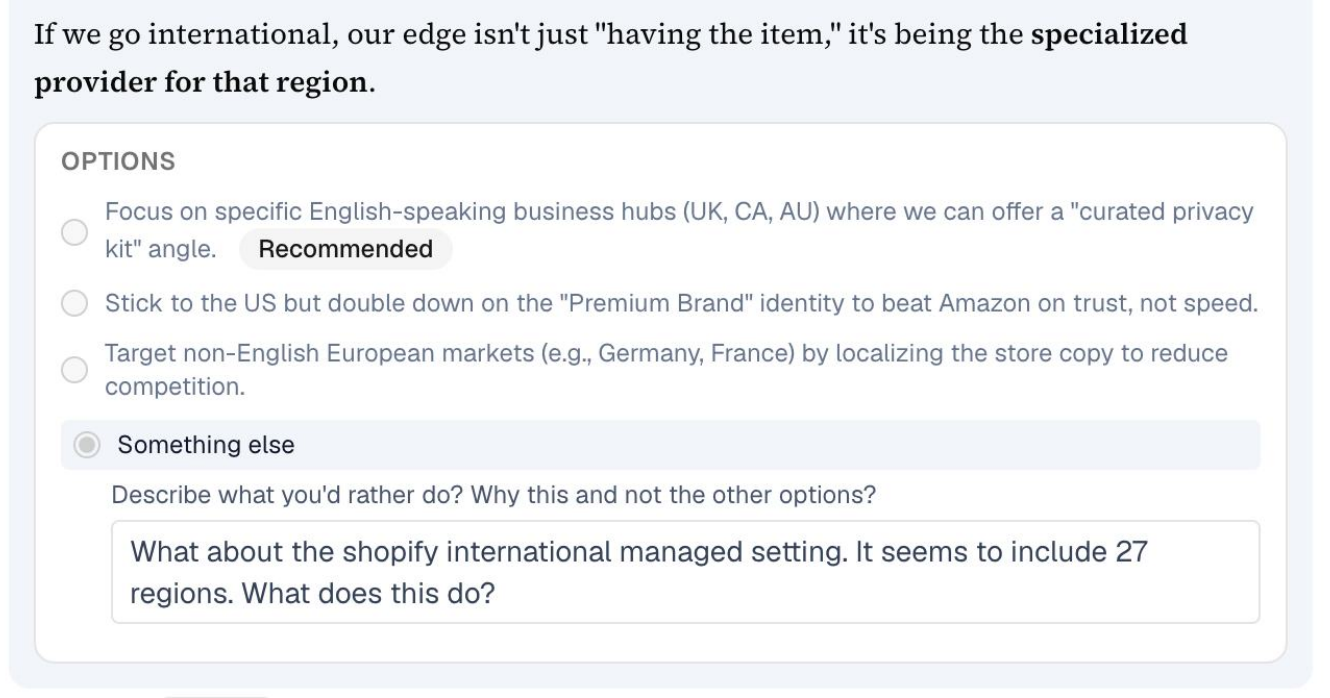}
    \caption{A list of options provided by Mira. In the screenshot, Mira recommends the first option. When selecting an option, users must enter a justification to keep chatting.}
    \Description{Screenshot of an option-selection widget embedded in a conversation with Mira. Several possible decisions are listed, with the first option marked as Mira's recommendation and an additional ``Something else'' option for rejecting the listed choices. After choosing an option, the participant is prompted to provide a justification before continuing.}
    \label{options}
\end{figure}

To study decision making, Mira's system prompt instructed her to elicit justifications for consequential decisions. When appropriate, Mira presents alternatives and indicates its recommended option in a widget (Figure~\ref{options}). Participants could select an option or choose ``Something else,'' but had to enter a justification before continuing.

\subsubsection{Reflection Logs}
\label{sec:reflection}

At the end of an active day, users can click on the ``End the day and reflect'' button to complete the reflection log (Figure~\ref{chat}c). The reflection log contains four required questions surrounding a critical decision made during the day:

\begin{enumerate}
\item What did you accomplish today, including activities and tools used outside Mira?
\item What was the most critical decision you made today?
\item What other options were considered or available, and how was the selected option chosen over them?
\item Was the decision based on previous experience with a similar situation?
\end{enumerate}

Mira is a research probe~\cite{probe} that integrates a chatbot with a persistent business context and a reflection log interface. We considered asking participants to use a general-purpose chatbot (e.g., ChatGPT) but abandoned this approach due to logistical concerns: with Custom GPTs, participants would need to configure the chatbot as a business partner themselves, and ChatGPT often requires new chat threads once conversations exceed length limits, so prior business context might not carry over. Using a custom-built chatbot avoided both the heavy setup and context loss.

\subsection{Procedure}

\begin{figure*}[h]
    \centering
    \includegraphics[width=\textwidth]{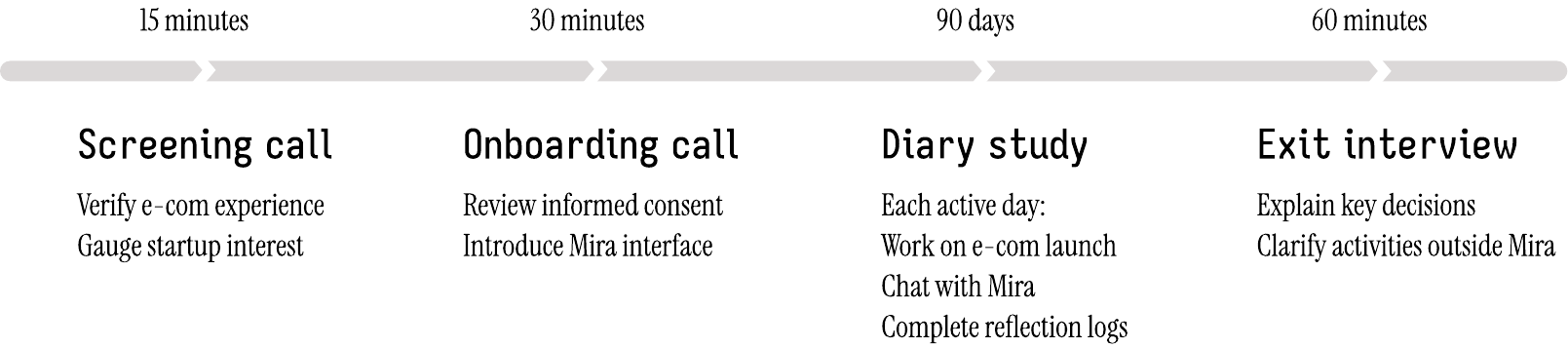}
    \caption{The main study consisted of four stages: a screening call, onboarding, the diary period, and an exit interview. We first conducted a 15-minute screening call to verify participants' prior e-commerce experience and interest in launching a new e-commerce venture. Eligible participants then attended a 30-minute onboarding session, during which they reviewed and signed the consent form and received an introduction to the Mira interface. After onboarding, participants began the diary study and worked toward launching a new e-commerce venture within 90 days. On active days with business-related activities, participants chatted with Mira and, at the end of each active day, completed a reflection log with four questions centered on a critical decision they made (Sec.~\ref{sec:reflection}). After the 90-day period, we invited participants who had established a storefront and completed more than 10 active days to a semi-structured exit interview. During the interview, the researcher and participant revisited the conversations and reflection logs, and the participant explained key decisions and clarified activities that had occurred outside Mira.}
    \Description{A horizontal timeline showing the four stages of the main study. The first stage is a 15-minute screening call to verify e-commerce experience and interest in launching a venture. The second is a 30-minute onboarding call covering informed consent and an introduction to the Mira interface. The third is a 90-day diary study in which participants select active days to work on their e-commerce launch, chat with Mira, and complete reflection logs. The final stage is a 60-minute exit interview in which participants explain key decisions and clarify activities that occurred outside Mira.}
    \label{study}
\end{figure*}

The main study consisted of four stages (Figure~\ref{study}). We conducted the study between April 2026 and August 2026.

We first conducted a 15-minute screening call and a 30-minute onboarding session. During onboarding, participants reviewed and signed the consent form, and received an introduction to the Mira interface. We recommended dropshipping as a fulfillment model given the relatively short study period. Without dropshipping, participants would need to source a product, and this could require a lengthy back-and-forth with suppliers. With dropshipping, participants simply imported products from a catalog provided by dropshipping platforms without contacting suppliers.

Additionally, we required participants to establish an e-commerce storefront (e.g., a Shopify store) rather than sell through a marketplace such as Amazon or Etsy. Marketplaces constrain how sellers present products and acquire customers. Requiring a storefront exposed a broader set of launch decisions, including branding, product presentation, storefront design, fulfillment policies, technical infrastructure, and customer acquisition. This allowed us to observe how participants and Mira navigated these decisions rather than having many of them predetermined by a marketplace platform.

After onboarding, participants worked toward launching a new e-commerce venture within 90 days. For any active days with business-related activities, they chatted with Mira. Active days did not need to be consecutive. For example, participants could order a sample on one active day, wait for two weeks for its delivery, and continue the next active day after two weeks. Participants could work both inside and outside Mira and were not required to use Mira as their only AI tool: they could use storefront builders, dropshipping platforms, advertising systems, social media platforms, other AI tools for content creation, and test physical products. At the end of each active day, participants completed a reflection log (Sec.~\ref{sec:reflection}).

After the 90 days, we conducted a 60-minute semi-structured interview with each participant on Google Meet. We recorded the interview with consent from the participant. To prepare for the interview, an author reviewed each participant's conversations and reflection logs to flag episodes requiring clarification.

Interviews began with participants' e-commerce experience before Mira. The researcher and participant then revisited the conversations and reflection logs that required clarification. We asked participants to reconstruct how particular decisions unfolded, explain why they chose one alternative over another, describe relevant prior experiences, clarify activities that had occurred outside Mira, and explain why they accepted, modified, or rejected Mira's suggestions.

\subsection{Data Analysis}

We transcribed the exit interviews using an online service and conducted an inductive thematic analysis~\cite{theme1, theme2} of participants' conversations with Mira, reflection logs, and exit interviews.

The first author first familiarized himself with the dataset by reading participants' conversations, reflections, and interview transcripts and conducting open coding. These initial codes captured the decisions made, the considerations they brought into those decisions, instances in which they accepted or challenged Mira, and how decisions were shaped by the interactions between Mira and a participant. The first author consolidated recurring concepts into an initial codebook.

The second author then independently coded the data. The two authors met regularly to compare interpretations, discuss disagreements, clarify code definitions, and refine codes. We subsequently grouped related codes into themes.

Through this iterative process, five themes emerged: 

\begin{enumerate}
\item What decisions are made during the launch?
\item What informs the decisions?
\item When do entrepreneurs retain the decision authority by pushing back on Mira's recommendations?
\item When do they delegate the decisions by following Mira's recommendations?
\item How do entrepreneurs divide decision-making work between themselves and Mira across multi-turn interactions?
\end{enumerate}

\section{Participants and Their Ventures}

To provide the backdrop for the five themes, this section first describes the participants and the ventures they created (Table~\ref{tab:participant_demographics}).

\begin{table*}[t]
\centering
\small
\begin{tabularx}{\textwidth}{l c C{0.8cm} X L{2.5cm} L{3cm} c}
\toprule
\textbf{ID} & \textbf{YoE} & \textbf{Gender} & \textbf{Product Niche} & \textbf{Paid Marketing} & \textbf{Non-Paid Marketing} & \textbf{Days Logged} \\
\midrule
P1 & 1 & F & Polyendocrine metabolic ovarian syndrome (PMOS) education and support (e.g., e-books and print-on-demand t-shirts) & Meta Ads & Facebook Page, GrowthHub365, Instagram, Tiktok & 20 \\ \lightrule
P2 & 5 & F & Heated knee brace & Meta Ads & Facebook Page & 26 \\ \lightrule
P3 & $\sim$20 & F & Eco-friendly sensory tools for children and families (e.g., sensory lap blankets and modular play couches) & N/A & N/A & 24 \\ \lightrule
P4 & 8 & M & Pallet liquidation & Meta Ads & N/A & 16 \\ \lightrule
P5 & $\sim$20 & M & Berberine & Meta Ads & Blog posts, Facebook Page, Instagram & 11 \\ \lightrule
P6 & $\sim$20 & M & Hidden-camera detector & Google Ads & N/A & 27 \\ \lightrule
P7 & 8 & M & Women's dresses and accessories & Meta Ads, TikTok Ads & N/A & 12 \\ \lightrule
P8 & 6 & F & Mental-health self-regulation and creative coping tools (e.g., digital therapy worksheets for stress, crochet kits, and coloring books) & Tiktok Ads & Instagram, Tiktok & 26 \\ \lightrule
P9 & 10 & M & Portable power stations & Meta Ads & Facebook Page & 28 \\ \lightrule
P10 & 5 & M & Steam grooming brush and disposable soap-infused dog sponge & Meta Ads & N/A & 28 \\ \lightrule
P11 & 3 & M & Rooted rosemary oil and rooted scalp massager & N/A & Instagram & 27 \\ \lightrule
P12 & $\sim$20 & M & High-ticket home wellness and recovery equipment (e.g., saunas and cold plunges) & N/A & Google Merchant Center, Klaviyo, Technical search engine optimization (SEO) & 26 \\ \lightrule
P13 & 4 & F & Portable baby bottle warmer & Meta Ads & TikTok, Instagram, Facebook Page & 28 \\ \lightrule
P14 & >10 & F & Luxury silk bandanas & Meta Ads & Instagram, Klaviyo & 25 \\ \lightrule
P15 & 2 & M & Gym accessories (e.g., chalk balls and gym lifting straps) & Meta Ads & Tiktok, Instagram & 19 \\
\bottomrule
\end{tabularx}
\caption{Participants and their ventures. The ``YoE'' column indicates how many years of e-commerce experience participants had. The paid and non-paid marketing columns show the marketing platforms used. The ``Days Logged'' column represents the number of active days they completed with Mira by day 90. An active day was deemed complete once a participant finished the reflection log for the day after chatting with Mira. P1, for example, finished 20 reflection logs by day 90.}
\label{tab:participant_demographics}
\end{table*}

\subsection{Data}

Across the 15 participants, we collected 10,486 conversation messages (5,236 from participants and 5,250 from Mira), 343 reflection logs, and 15 hours of exit interviews. Participants sent an average of 15.3 messages to Mira per day.

\subsection{Participants' Backgrounds}

During the exit interview, we had a deep dive into participants' e-commerce experience before Mira. While all participants had owned e-commerce businesses before, their backgrounds were diverse.

Some participants were e-commerce veterans with long histories of operating online businesses. Over the past 20 years, P12 had held director and vice president roles at various direct-to-consumer (D2C) and business-to-business (B2B) manufacturers and brands. By the time of the study, he was also running his own digital marketing and e-commerce consulting agency. P14 had worked in digital advertising for e-commerce brands since 2015. She operated a Shopify wall-art business from 2020 and grew her business to over a million in gross revenue before selling it.

Some participants were smaller-scale operators. P2 worked on e-commerce as a side hustle. She operated an online fashion boutique from 2021 to 2023, which generated a few thousand dollars in profit. She later experimented briefly with a dropshipping shoe store. P13 began in 2022 with an Etsy shop selling customized vinyl products such as decorated cups and keychains, which she promoted through TikTok Lives where viewers could watch her make products.

Other participants focused on client work. Their expertise was shaped by doing e-commerce work for other businesses, sometimes despite modest outcomes in their own stores. For example, P9 described a decade of e-commerce-related experience spanning his own Shopify stores, advertising, chatbots, and data-pipeline work. He had a print-on-demand jewelry store that generated fewer than ten orders. Most of the commercial value he had created came from running advertising or technical work for others.

\subsection{Product Niches}

Table 1 summarizes the product niches participants pursued. 

While we recommended dropshipping to source their products, some participants moved away from dropshipping. P4 purchased pallets of Amazon returns from a supplier in his personal network and held an inventory of liquidated pallets in his warehouse. P3 pursued direct relationships with US-based manufacturers to source eco-friendly sensory tools for children and families (e.g., sensory lap blankets and modular play couches).

P1 and P8 both had digital and physical products. Specifically, P8 used a hybrid model combining digital inventory, dropshipping, and physical stock. P8 sold digital mental-health products that could be downloaded upon payment. She had coloring books (see Figure~\ref{tiktok}) fulfilled through a dropshipping platform. Additionally, she purchased small batches of crochet kits from Alibaba to stock and fulfill directly from her home.

Other participants, however, relied solely on a dropshipping model for their product sourcing and fulfillment.

\subsection{Focus of Business}
\label{sec:bus-focus}

We observed that the participants' ventures fell on a continuum between founder-focused and product-focused approaches.

\subsubsection{Founder-Focused Ventures}

In a founder-focused venture, the entrepreneur’s identity and personal experiences are central to the value proposition. The goals are self-expression and community building. These businesses typically originate from lived experiences, often featuring prominent founder notes and photographs to cultivate a connection with customers.

For example, P1 had struggled with Polyendocrine Metabolic Ovarian Syndrome (PMOS) but successfully reversed her symptoms. She recalled wondering \textit{``how many women were out there facing similar problems.''} This led her to launch a venture selling e-books to share how she restored her health.

Similarly, P8 integrated her professional background as a therapist with her personal passion for crafting. Her storefront (Figure~\ref{fig:teaser} bottom middle) curated a set of mental-health self-regulation and creative coping tools (e.g., printable therapy worksheets and crochet kits). Rather than presenting the business as an anonymous collection of dropshipped products, her storefront included a ``Meet Your Resident Therapist'' founder's note section, directly tying the product catalog to her personal story.

\subsubsection{Product-Focused Ventures}

In a product-focused venture, functional product benefits were the main value proposition. Profit maximization is the overarching goal. For instance, when selecting what product to sell, P5 evaluated data about demand, profit margins, saturation, supplier availability, expected ROI, and the possibility of repeat purchases before deciding to sell Berberine supplements. In this model, the defining criteria for product selection hinged on commercial viability---``Can we make a profit?''---rather than personal resonance.

\section{What Are the Decisions?}
\label{sec:what-decisions}

Our qualitative analysis revealed decisions across seven stages of launching an e-commerce venture. Although we present these stages in a specific order, participants did not move through them linearly. For example, some participants adopted a product-first approach by deciding what product to sell and then looking for a supplier to source the product. Others adopted a supplier-first approach by first choosing a dropshipping platform and then selecting products from a product catalog (see Figure~\ref{cj}).

\subsection{Venture Scope and Product}
\label{sec:product}

Participants decided what the business should sell and whether to sell one or multiple products.

P13 decided to sell a portable bottle warmer because warming bottles while traveling was a problem she had experienced herself as a parent: \textit{``This is something that I've struggled with [...] ever since my daughter was a newborn. We would go into places and [...] we don't have a warmer.''}

P9 pivoted to selling portable power stations after examining the competition. He asked Mira to compare a LoRa-based pet tracker and a portable power station. He wanted \textit{``to see which one looked the most profitable, the easiest to sell, and did best with the audience that we chose.''} Mira suggested that the pet-tracking market was already crowded by established products. He then chose portable power stations where he saw greater opportunity for differentiation.

Participants also decided whether their store should revolve around one product or carry a broader catalog of multiple products. P13 decided to focus on one product because doing so allowed her to concentrate her marketing efforts. P12 made the opposite decision. His store sells a collection of saunas and cold plunges: \textit{``It definitely helps having multiple categories because then I can resell other products to the same customers.''}

\subsection{Supply and Fulfillment}

Participants decided how they could provide a product to customers.

One option was to use a dropshipping platform that handled sourcing and fulfillment. For example, P5 decided to source his Berberine supplement through a private-label dropshipping platform whose catalog could be connected directly to Shopify.

Other participants decided to seek supplier relationships directly. P3, for example, eventually decided to source from US-based manufacturers: \textit{``I would have to see the specific product. I am leaning toward Made in the USA from start to finish. I think that's what parents are looking for, especially home-school parents.''}

Participants could also decide to hold and fulfill inventory themselves. P8 wanted to source specific crochet kits and could not find them on dropshipping platforms. Since dropshipping was not an option, she decided to purchase a small quantity of crochet kits. She kept them at home and planned to fulfill those orders herself.

\subsection{Market Positioning and Offer}
\label{sec:price-decision}

Participants also decided their target audience, pricing, and shipping offer.

P8 decided to target Gen Z for her store. In the interview, she explained that she was Gen Z herself and targeting this group \textit{``felt natural''}: \textit{``I think it's a very interesting generation to begin with when it comes to mental health and a lot of stuff that we've gone through [...] Living in it and being aware of the humor, the language, the aesthetics [...] it felt natural.''}

P13 considered selling her milk bottle warmers at \$49.99. Mira suggested this pricing, but P13 asked Mira to research competitors to make sure the product was competitively priced and profitable before accepting it.

Some participants decided to offer free shipping based on their own experiences as customers. When Mira presented free shipping, flat-rate shipping, and tiered shipping as alternatives, P3 selected free shipping, explaining, \textit{``As someone who shops online (frequently!) free shipping is very attractive, especially for higher-ticket items.''}

\subsection{Brand and Storefront}
\label{sec:brand-decision}

Participants decided how the business should present itself to customers, including brand names, store copy (e.g., product titles and descriptions and About Us pages), store visuals (e.g., hero banners and typography), and store structure.

P14 decided on a brand name after Mira proposed several naming directions for her luxury bandana business. First, she selected an \textit{``Abstract Minimalist''} direction since it \textit{``resonates the most''} with her vision. Then, she chose a specific brand name by \textit{``using a unique word that has a meaning related to the brand and products.''}

P12 decided to rewrite supplier-provided descriptions for his saunas and cold plunges rather than reuse them directly. In his reflection logs, he wrote that he had standardized the descriptions and \textit{``stripped the sketchy health claims from a few suppliers for compliance.''} In the interview, he explained that he removed claims that were \textit{``not scientific,''} because US regulations prohibited him from \textit{``overstating what a product can do in advertising.''}

For the About Us page, participants considered what story the store should tell about its founder. P12 decided against the founder narrative. Rather than having an About Us page about himself, he wanted it to explain the business's approach to curating wellness products. In his words, \textit{``No founder story to tell with a dropshipping store, so we built the whole page around how we choose products.''}

When designing hero banners, some participants thought about whether these images fit the brand. P14 decided that the storefront should focus heavily on lifestyle images that conveyed the product as a luxury accessory rather than a generic catalog item. Figure~\ref{fig:teaser} top left shows the hero banner on her homepage.

For the typography, P14 used Instrument Serif for headings and Instrument Sans for the body since she thought the combination \textit{``looked premium.''}

For store structure, P10 designed the layout of a \textit{``Featured Collection''} section on the homepage and chose to use a grid layout of pet-care products in this section.

\subsection{Business and Technical Infrastructure}

Business and technical infrastructure decisions included whether to incorporate the business, how to configure tracking, which payment options to support, and how to address compliance and regulatory requirements.

To reach out to suppliers of high-ticket wellness equipment (e.g., saunas), P12 decided to register a limited liability company (LLC). He registered an LLC in Georgia and then applied for an Employer Identification Number (EIN), telling Mira, \textit{``I now have my LLC ... and am now applying for an EIN so I can reach out to suppliers.''} Creating an LLC was a decision connected to his planned sourcing model.

P2 decided to configure a Meta Pixel before launching paid advertising campaigns. Meta Pixel tracks the demographics of people who click on an ad on Facebook and Instagram. As P2 put it, \textit{``I think it's smarter to get to know who's interested in our product.''}

P6 sold hidden-camera detectors. He reasoned that offering cryptocurrency as a payment option fit the privacy-oriented positioning and could differentiate his store from Amazon. Hence, his store accepted cryptocurrency payments.

Some participants dealt with compliance and regulatory requirements. For example, P5 sold supplements and got flagged by Google Merchant Center for some product descriptions. He suspected that terms such as \textit{``Fat Burner''} created compliance risks. He and Mira decided to audit the affected product copy before appealing the decision to Google.

\subsection{Customer Acquisition and Launch}
\label{sec:market-decision}

Participants decided how and when to expose the business to potential customers. Decisions included which marketing channels to use, which marketing angles to test, which advertising creatives to use, and how to launch the business.

P2 decided to make Meta Ads a primary acquisition channel for her heated-brace business. She reasoned that Facebook provided access to her target audience. In a reflection log, she said, \textit{``I decided to focus on older people who are struggling with mobility [...] I'm planning on utilizing Facebook ads and I think that is a good place to capture that demographic.''}

P10 decided that the central marketing angle for his pet steam brush should be anxiety-free bonding between the owner and the pet. When Mira proposed three marketing angles (wellness, bonding, and home hygiene), he selected the bonding angle because it \textit{``describes the product and emotional connection better.''}

\begin{figure}[h]
    \centering
    \includegraphics[width=0.5\columnwidth]{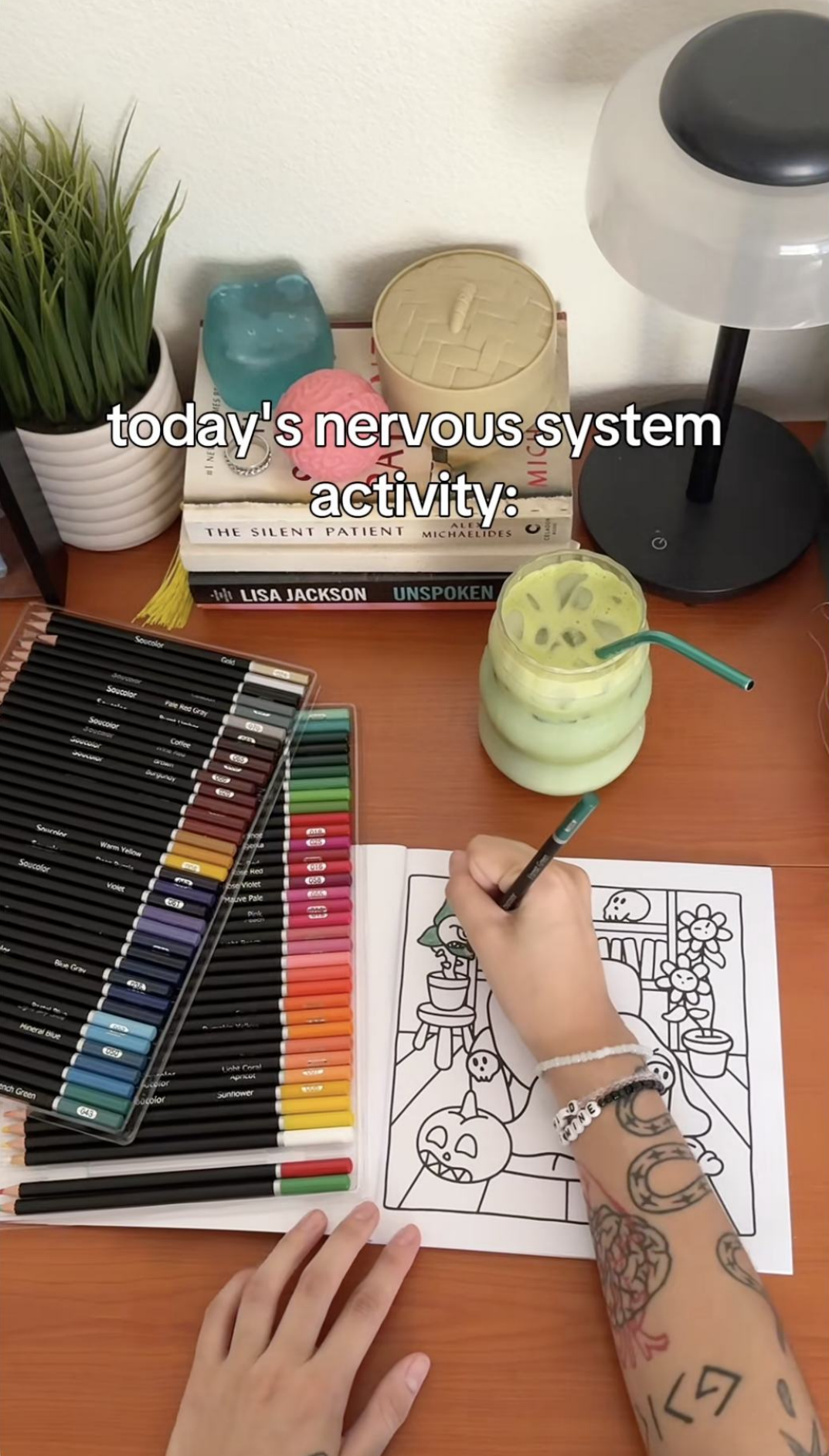}
    \caption{Screenshot from a TikTok video created by P8 illustrating her use of a coloring book as a nervous system regulation activity. The video feels organic with one text overlay.}
    \Description{Screenshot of a vertical TikTok-style video showing a participant using a coloring book as a nervous-system regulation activity. The video uses a simple, informal composition with a single text overlay rather than multiple shots or elaborate editing.}
    \label{tiktok}
\end{figure}

P8 decided that her advertisements should look more like ordinary TikTok content than polished advertising. Mira proposed a 15-second \textit{``chaos-to-calm''} video with multiple cuts. P8 rejected it because it felt \textit{``too produced,''} suggesting instead \textit{``one single shot for a video, then one text overlay''} (Figure~\ref{tiktok}). During the interview, she explained that the low-effort videos felt \textit{``more relatable,''} which she believed helped them perform better.

\begin{figure}[h]
    \centering
    \includegraphics[width=\columnwidth]{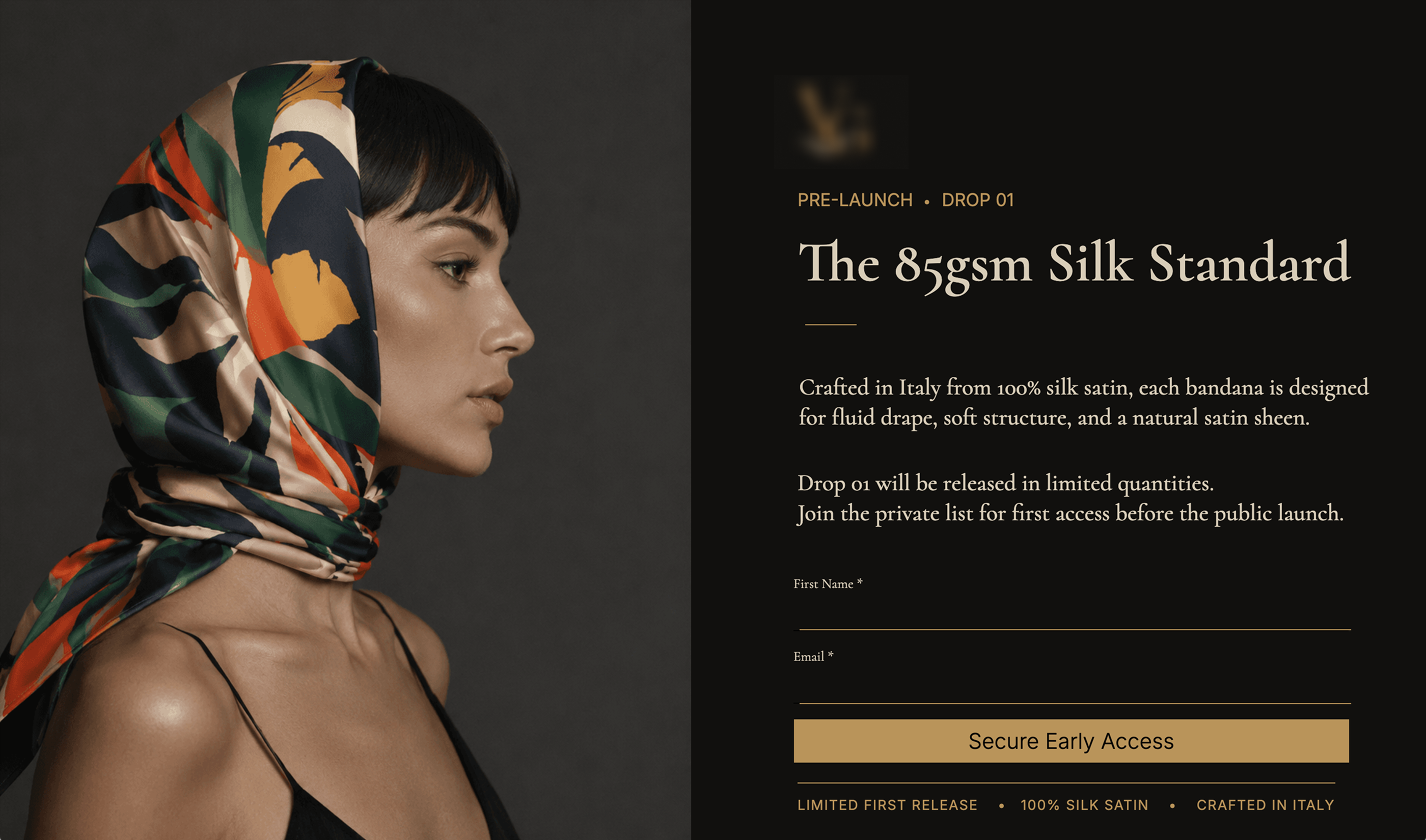}
    \caption{A landing page for signing up to buy luxury silk bandanas created by P14.}
    \Description{Screenshot of a pre-launch landing page for a luxury silk-bandana brand. The page uses product imagery and premium brand styling to present the bandanas and invites visitors to provide their email address to sign up before the store's official launch.}
    \label{prelaunch}
\end{figure}

P14 decided to start a pre-launch campaign rather than directly opening her store. She created a landing page that allowed customers to sign up to buy the luxury silk bandanas (Figure~\ref{prelaunch}) and advertised the landing page using Meta ads. From the number of people who signed up, she could learn about the demand for her product. During the interview, she said that she adopted this approach because she had worked in pre-launch marketing \textit{``for years''}.

\subsection{Evaluation and Adaptation}

Evaluation and adaptation decisions included updating advertising settings based on advertising metrics, producing new creatives based on advertising metrics, updating the storefront after diagnosing conversion problems, and deciding whether the business should continue at all.

Participants often uploaded screenshots showing advertising and conversion metrics and asked Mira for advice on how to adjust their campaigns. For example, P2 uploaded screenshots showing that her Meta advertisement had generated 256 impressions but no sales. Mira recommended pausing the advertisement and replacing it with a higher-incentive retargeting campaign, which P2 followed.

Advertising metrics could also lead participants to create different ad creatives. P14 observed high customer acquisition costs during her pre-launch campaign. She decided to create a new advertisement using a fresh silk close-up image and compared it against the existing advertisement. In the reflection log, she explained, \textit{``The current ads are showing strong interest, but the high CPM suggests that the hook or audience may be too narrow. Testing a sensory-focused creative gives us a better chance to lower acquisition costs.''}

Participants also decided to change the storefront after auditing the site with Mira. P13 asked Mira to audit her site. Mira suggested adding logos of milk bottle brands under the price to indicate that her warmer was compatible with most bottle brands. P13 added the list of logos to her site.

Finally, evaluation could reopen the most fundamental decision: whether the business should continue. Near the end of the study, P6 had spent \$150 on Google Ads over roughly 72 hours and received no sales. He concluded that the hidden-camera detector was too readily available on Amazon for his unknown store to compete on trust. P6 decided to shut down the store.

\section{What Informed the Decisions?}

The previous section characterizes what participants decided. These decisions were informed by decision resources ranging from explicit knowledge (e.g., P2 decided to use Facebook because her target audience (older people) had a presence there) to intuition (e.g., P14 used Instrument Serif in her storefront because the font felt premium). This section discusses four broad types of decision resources.

\subsection{Personal and Experiential Grounds}

Personal and experiential grounds came from participants' own experiences in the world unrelated to their e-commerce expertise. We observed three forms: social understanding, preferences and values, and physical-world experience.

\subsubsection{Social Understanding}
\label{sec:social-understanding}

Participants drew on knowledge of particular groups of people and the social worlds in which they participated. Being a member of Gen Z, P8 understood this population. She described \textit{``living in it''} and therefore already understanding its humor, language, and aesthetics. This social understanding informed not only her target-audience selection but also judgments about copy and aesthetics.

P13's identity as a parent directly informed her decision to sell a portable bottle warmer. Her familiarity with the problem allowed her to judge whether the product addressed a real need and how she might speak about that need to other parents: \textit{``That's why I picked that product because it's something that I can relate to and [...] if I can relate to it I know a lot of parents can as well.''}

Having lived with PMOS herself, P1 felt the frustrations faced by women with the condition. When choosing a headline for her Meta advertisement, she selected one with a frustration-focused message because she believed that women with the condition could recognize the frustration expressed in the copy: \textit{``Most women with this condition already understand the frustration of having this disease.''}

\subsubsection{Preferences and Values}
\label{sec:value-decision}

Participants' personal preferences informed decisions around branding and aesthetics. P14, for example, had a preference for an elegant aesthetic. She wanted to create a brand that focused on the \textit{``elegance of an accessory like bandana, how it elevates the look, how the design is unique and how the quality sets it apart.''} This preference informed several branding decisions. When considering naming directions, she preferred an abstract minimalist approach because she \textit{``wanted a name that conveys a message of luxury.''} She then selected a brand name because, as she explained, \textit{``I love using a unique word that has a meaning related to the brand and products.''}

Participants also made value-laden decisions. For instance, P6 wanted to explore gray-market product categories with Mira. These products tended to have less competition and high profit margins. However, he drew a boundary around products aimed at vulnerable users: \textit{``I don't feel comfortable with gray market products aimed at health/beauty, medical, pets, the elderly, or children.''}

\subsubsection{Physical-World Experience}
\label{sec:physical-exp}

\begin{figure}[h]
    \centering
    \includegraphics[width=\columnwidth]{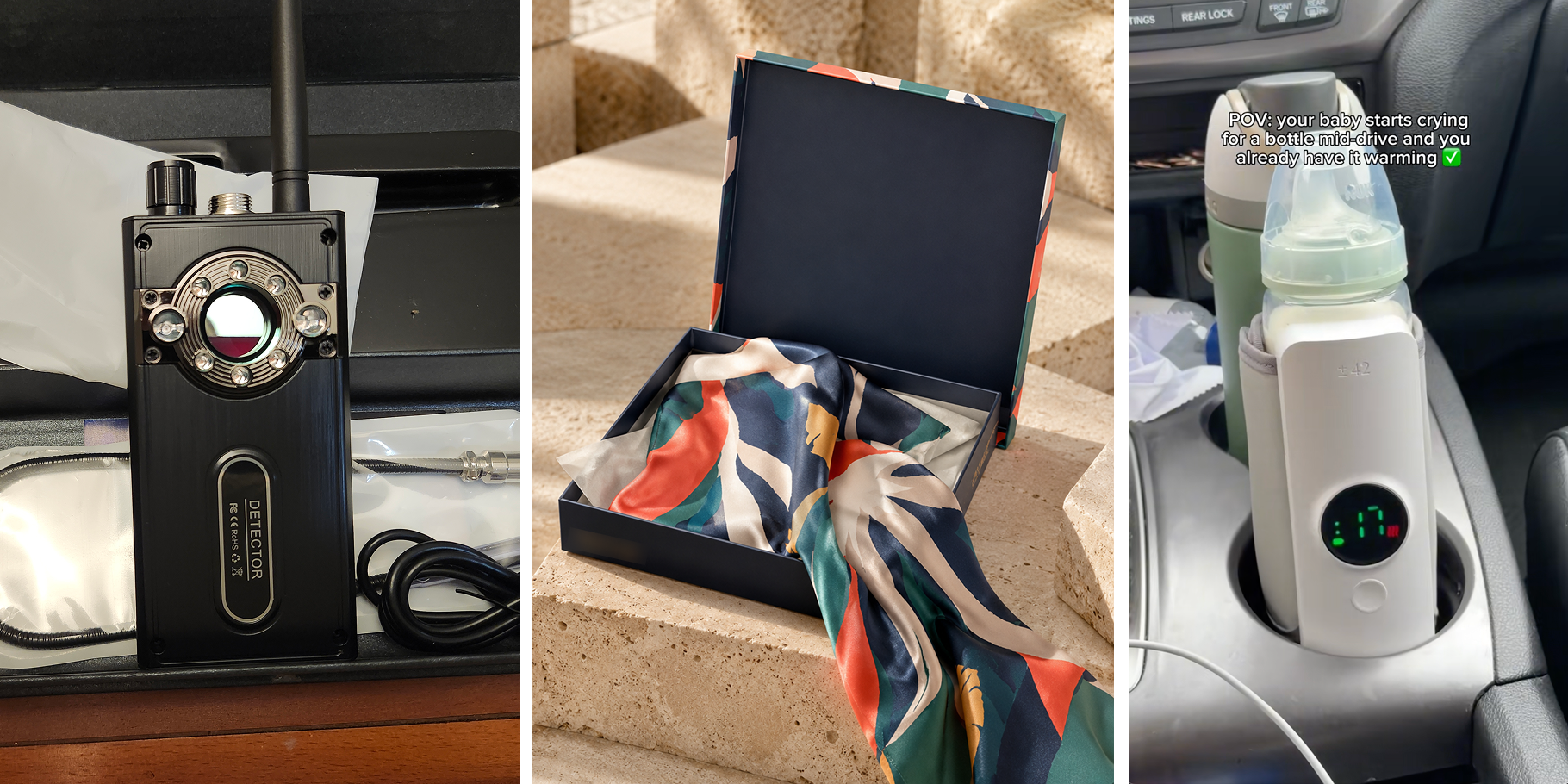}
    \caption{Product samples ordered by participants: a hidden-camera detector ordered by P6 (left), a silk bandana ordered by P14 (middle), and a milk bottle warmer ordered by P13 and used in her TikTok videos (right).}
    \Description{Three photographs of physical product samples arranged from left to right: a hidden-camera detector, a silk bandana, and a portable baby bottle warmer. The images illustrate products that participants obtained and physically inspected during the study.}
    \label{samples}
\end{figure}

A few participants ordered product samples to assess quality before putting them up for sale (Figure~\ref{samples}). For example, P8 ordered multiple product samples. Although the products looked acceptable online, she found that some felt cheap after handling them: \textit{``Next is the axolotl crochet kit, everything looks good except the crochet hook seems cheap and the eyeballs aren't safety eyes, they're just little black half domes that look like they have to be hot-glued on.''} She excluded this crochet kit from her product collection.

P15 regularly went to the gym and was familiar with the gym environment. He generated video advertisements with AI that showed how his gym accessories were used in a gym. He determined if a video looked plausible based on his understanding of the gym. From the AI videos, he noticed that the dumbbells were arranged unlike those in an actual gym, a person's deadlift form was incorrect, or a script did not sound like something a gym-goer would naturally say: \textit{``Sometimes AI doesn't have as much human experience of going to the gym.''}

\subsection{Commercial Knowledge and Resources}

Participants also drew on knowledge and resources acquired through their prior e-commerce experiences. These included social capital, knowledge about suppliers, knowledge of what converts or how to sell, and knowledge of how to test a market.

\subsubsection{Social Capital}
\label{sec:inform-social-capital}

Existing relationships could make opportunities available that would otherwise have been difficult to access. P14 entered the study with a supplier she knew through her previous wall-art business. The supplier carried both home-decor and fashion products. She saw bandanas in its catalog, explaining \textit{``the whole idea of [...] making bandanas print-on-demand came from that.''} Her prior commercial network therefore affected the product niche she pursued during the diary study.

P4's liquidation business relied even more directly on a scarce connection. He explained that access to Amazon-return pallets was difficult to obtain and that a connection provided pallets of returned merchandise.

\subsubsection{Knowledge About Suppliers}

Participants also decided how to present their businesses to suppliers to get approval to resell the suppliers' products. P12 had worked with manufacturers and brands for 20 years. He used his industry network to become a reseller for his own apparel store. He described supplier outreach as \textit{``a lot of trial and error.''} He might approach \textit{``five or 10 different vendors''} and have only a few accept him. During the study, when Mira offered two ways to pitch his business to prospective suppliers, P12 chose a pitch that emphasized partnership and customer education, stating that this angle highlighted \textit{``better lifetime value to the suppliers''} and was what suppliers wanted.

\subsubsection{What Converts and How to Sell}

Participants' e-commerce experience also informed decisions to attract more organic traffic from chatbots and search engines. P5 had previously worked on GEO. He was the only participant who wrote blog posts for marketing. He explained that the blogs \textit{``feed the generative engines''} to improve the visibility of his store in chatbots. Similarly, P12 followed an SEO playbook for new stores by first researching the search terms potential customers used for his products (saunas and cold plunges): \textit{``with any new store like this [...] use a tool like Ahrefs to do a deep dive into keyword phrases.''} With the key phrases, he decided to include them in product descriptions.

Content creation experience also informed decisions to attract attention on social media. Before the study, P13 had promoted her Etsy store through TikTok Lives and regular posting. When making UGC video advertisements with her toddler, she chose marketing hooks that could \textit{``stop scrolling''} on TikTok: \textit{``If you don't grab their attention in those 3 seconds, then they're just going to scroll past your content.''}

\subsubsection{How to Test the Market}

P14 brought a playbook for testing a market before launch. She had worked in pre-launch marketing for years. Her pre-launch playbook involved creating a landing page for people to sign up with their emails (Figure~\ref{prelaunch}) and advertising the landing page with paid advertising to gather email leads. She would launch the store only when the metrics from the pre-launch campaign were strong. She decided to apply this playbook when launching her venture: \textit{``I thought this was a great opportunity to use my experience in pre-launch and apply it here. [...] These bandanas are also expensive. So I wanted to know if [...] people are really willing to spend that much.''}

\subsection{External Evidence and Constraints}

The previous two sections discussed how participants' non-commercial and commercial experiences in the past informed decisions. External evidence and constraints are information outside participants' prior experience. They often emerged from the ongoing business. We distinguish data, constraints, and Mira's recommendations.

\subsubsection{Data}

Metrics from advertising platforms could inform decisions to improve the conversion rate. For instance, P2 ran paid advertisements on Meta and found that 98.2\% of visitors to her heated-knee-brace site never added the product to their cart. She decided to make changes to the landing page rather than adjusting the advertisements: \textit{``The fact that people were getting to the site, but not checking out told me that site changes were needed, not ad changes.''}

Competitor data similarly informed decisions. P3 sold sensory products. After reviewing the prices of comparable products at clinical and boutique sensory stores, she chose to price her products approximately 15--20\% higher than the clinical sites, explaining that \textit{``parents are looking for the best for their children.''} She viewed the price premium as a way to signal quality and build trust that could encourage repeat purchases.

\subsubsection{Constraints}

Compliance requirements constrained what participants considered permissible. P12 decided to remove health claims from supplier-provided descriptions of saunas and cold plunges. He explained that U.S. regulations restrict overstating wellness products. These legal constraints therefore bounded how he was willing to describe and advertise the products.

Participants' own available resources were another constraint. P8 had limited time and production equipment: \textit{``It's not like I have a huge production setup or [...] tons of time to film and edit [...] I have a tripod that I can use for my phone for filming, but I don't have a ring light or a good place that has good lighting.''} Hence, she decided to make faceless low-production TikTok videos to advertise her store: \textit{``I think with faceless content, it just felt more sustainable in terms of time and scheduling. It's a lot easier just to prop your phone up while you're doing something and just capture that.''}

\subsubsection{Mira's Recommendations}

Mira itself was a decision resource. In some cases, participants accepted a recommendation with little additional reasoning of their own. For example, P10 uploaded some product images and asked Mira for feedback. Mira noticed that the product images contained supplier logos and suggested removing them, to which P10 responded, \textit{``I will remove it.''} Sections~\ref{sec:retain}-~\ref{sec:divide} discuss in greater detail how participants rejected or followed Mira's recommendations.

\subsection{Intuitive Judgments and Gut Feelings}

For aesthetic decisions, in particular, participants sometimes appeared to know that an option was appropriate without readily articulating an explicit rule or body of evidence that produced the judgment. These judgments could be grounded in intuition~\cite{knowing-without-why} and gut feelings~\cite{gut-feelings}.

For example, P8 questioned Mira's suggestion to add sand art to her product collection because she was \textit{``feeling iffy''} about \textit{``how much it'll match the vibe of the rest of the store/if it will reach the same audience.''} She instead decided to add fidget jewelry to her store. She felt that fidget jewelry fit the store better. Here, whether a product \textit{``fit''} the business was recognizable to her even when she did not articulate explicit rules for evaluating brand fit.

\section{When Do Participants Retain Decision Authority?}
\label{sec:retain}

As participants worked with Mira to launch their ventures, Mira recommended courses of action. They sometimes pushed back on these recommendations to retain decision authority. We observed three recurring situations.

\subsection{When Participants Had Relevant Experience}
\label{sec:relevant-exp}

Participants retained decision authority when their prior experience gave them a basis for challenging Mira's recommendations. 

P12 had experience establishing supplier relationships for his own e-commerce business. His experience appeared to give him a basis for deciding how supplier relationships could be approached. During the study, Mira drafted a reusable outreach script for prospective suppliers, but P12 rejected the approach: \textit{``I don’t think I will need a script [...] I can make it for each supplier I reach out to.''} Later, Mira proposed to add a link to a landing page in the outreach emails so suppliers perceive the business to be more credible. P12 instead decided to send the emails immediately without a link. He explained, \textit{``These sites work with dropshippers every day, in a sense, there is not much reason to differentiate myself from any other dropshipper, other than providing an extra touch of what my site will do for them.''}

Similarly, P6 had been working in e-commerce for 20 years. He was aware of the competition if he sold products that were already on Amazon, Walmart and Walgreens. On day 1, Mira proposed several product niches including content creation tech and enhanced home comfort. P6 rejected them all, stating \textit{``I'm not sure I like any of these. Each of these products feel like they probably have significant competition.''} In the interview, he explained the commercial principle behind this pushback: \textit{``I'm a firm believer that there's only two ways to sell things. You could sell it on Amazon or you have to sell something that Amazon will not sell. If you try to compete with Amazon, you're just about doomed.''}

\subsection{When Decisions Reflected Preferences or Values}
\label{sec:preference-value}

Participants also pushed back when Mira's recommendation conflicted with what they personally wanted the business to be.

First, participants had preferences. P8 already had a particular aesthetic in mind for her store. Mira initially proposed several branding directions, including \textit{``Mindful Maker''} and \textit{``Minimalist/Abstract.''} P8 rejected these directions. She wanted to \textit{``cater specifically to the Gen Z audience''} and showed Mira screenshots of her Etsy store so Mira knew \textit{``the vibe''} P8 was thinking. Mira then changed her recommendations toward the Y2K and \textit{``cozy-chaotic''} aesthetic reflected in the Etsy store.

Participants also made value judgements against Mira’s recommendations. When exploring what products to sell, P6 considered gray-market products with less competition. Mira then proposed some products in the healthcare / medical space (e.g., electrical muscle stimulation face sculptors). P6 had concerns about selling products to vulnerable customers. During the interview, he said, \textit{``I'm fine if I provide you a gray-market surveillance camera. I'm not fine providing you something that might harm you.''}

\subsection{When Decisions Depended on Social or Physical Information}
\label{sec:social-physical}

Participants gained information as they participated in the social and physical world. Such information could form the basis for rejecting Mira's recommendations.

P6 declined Mira's proposal based on his interaction with suppliers. At the beginning, P6 wanted to sell custom Damascus steel knives as a commemorative gift for the US 250th Anniversary. Mira recommended finding Chinese manufacturers from Alibaba. Following the advice, P6 contacted product sourcers on Alibaba, Facebook, Upwork, and Freelancer. He received responses but noticed that many responses appeared to be AI-generated. After weeks of unsuccessfully trying to establish a workable supplier relationship, he concluded, \textit{``I'm skeptical a boutique knife business can be created in this space without already having a relationship with a supplier/producer.''} He then abandoned Mira's proposal to manufacture the custom knife in China.

Sometimes, participants rejected Mira's proposal after interacting with physical product samples. P13 ordered a sample of baby bottle warmer and used it for creating TikTok videos (Figure~\ref{samples} right). The warmer is a device that is wrapped around a bottle, but the bottle itself is not part of the warmer. With an impression that the bottle is part of the warmer, Mira proposed an advertising shot in which P13 would pour milk or water into the device. P13 corrected Mira and Mira acknowledged the mistake.

\section{When Do Participants Delegate Decision Authority?}
\label{sec:delegate}

As Mira proposed a recommendation, participants sometimes delegated the decision to Mira---they let Mira decide since they did not have a relevant basis for making the decision themselves. We identified two recurring situations.

\subsection{When Participants Lacked Relevant Knowledge}

While our participants had e-commerce experiences, their expertise did not cover all activities when launching an e-commerce venture. They relied on Mira's recommendations when they did not have relevant knowledge.

As discussed in Section~\ref{sec:social-physical}, P6's weeks-long search for a Chinese knife manufacturer ended in failure. He reflected that he had relied on Mira's suggestion because he lacked sourcing experience in this product niche: \textit{``I don't know the ins and outs of some of these businesses, and I was depending on you (Mira) to help me navigate those waters.''}

Besides sourcing knowhow, other participants depended on Mira for troubleshooting decisions (e.g., how to set up Shopify, adjust advertisement settings on Meta Ads, and update their storefront to improve conversion). For example, P13 delegated the diagnosis of a storefront-conversion problem since she had no experience in conversion auditing. She first showed Mira her metrics on Meta Ads. Mira commented that many people clicked on her advertisement but no customers added the product to their carts. Mira proposed to check the "Add to Cart" button on mobile to see if the button worked. P13 followed.

\subsection{When Participants Had No Strong Preference}

Participants also let Mira decide when they had no strong preferences. For example, Mira proposed several typography for P9's storefront. One example was to use bold, condensed Sans-Serif with a palette of matte black, slate grey, and safety orange. P9 accepted it and said \textit{``I have no preference as far as design. Mira's recommendations are good enough.''} He similarly followed Mira's recommended logo direction. He commented that \textit{``For the brand identity, I chose to go with Mira's recommendations because I didn't have any specific ideas.''}

\section{How Do Participants Divide Decision-Making Work?}
\label{sec:divide}

The previous two sections looked at a decision to determine who made the decision. If participants retained decision authority, they made the decision; if participants delegated decision authority, Mira made the decision.

This section looks at the decision-making process to determine the roles participants and Mira took when dividing the work in making a decision. We identified three role combinations.

\subsection{Mira Decided, Participant Operated}
\label{sec:ai-active}

In this pattern, Mira was a \textit{decision maker} while the participant was an \textit{operator}: Mira took an active decision-making role by determining what should happen next while the participant passively executed on Mira’s decision by interacting with external systems and the physical world. We have provided examples in Section~\ref{sec:delegate}.

\subsection{Participant Decided, Mira Obtained Context}
\label{sec:ai-passive}

In this pattern, the participant was a \textit{decision maker} while Mira was a \textit{context gatherer}. Participants made decisions and took actions in Shopify, supplier relationships, advertising tools, or other parts of the business, and then brought the resulting state back into the conversation. Mira obtained this context either because the participant volunteered it or because Mira asked about it. Her subsequent recommendations then adapted to the new information.

Sometimes, participants volunteered to tell Mira what happened outside of the chat interface. For two weeks, P5 worked on the store without talking to Mira. During this time, he revised the homepage, configured shipping and fulfillment, published blog and social-media content, and ran Instagram promotions. After the two weeks, he returned to Mira and shared his progress. Mira proposed verifying that conversion tracking worked, but P5 responded that it had already been done. Mira incorporated this additional context and suggested adding a section about how Berberine works to the landing page instead.

Other times, Mira elicited context more proactively. For example, P3 and Mira decided to obtain an EIN before reaching out to suppliers. P3 returned to Mira after several days away. Before P3 volunteered any update, Mira asked whether she had obtained her EIN. P3 explained that she had called the IRS, waited on hold for 38 minutes, and was told to wait another 8--10 business days. Mira incorporated these updates and moved on to work that could proceed while the administrative process of getting an EIN remained unresolved.

\subsection{Mira Recommended, Participant Transformed}

In this pattern, Mira acted as a \textit{recommender} while participants were \textit{transformers} who transformed her proposals. Mira first provided a recommendation. Participants pushed back by introducing decision criteria based on their experience (Sec.~\ref{sec:relevant-exp}), providing information about their preferences or values (Sec.~\ref{sec:preference-value}) or adding social and physical context (Sec.~\ref{sec:social-physical}). With the new information, Mira then revised her proposals. This could be an iterative process that spanned multiple conversation turns or days. Mira took an active role in Section~\ref{sec:ai-active} and a passive role in Section~\ref{sec:ai-passive}. Here, a decision bounced back and forth between Mira and the participant, and Mira took a role between active and passive in decision making.

P6 offered an example for this trajectory: Mira proposes $\rightarrow$ participants provide context $\rightarrow$ Mira revises $\rightarrow$ participants ultimately decide. Over the course of a month, Mira suggested looking for Chinese manufacturers to produce his commemorative knives. P6 learnt that many of them replied using an AI and brought this experience back to Mira, who recommended finding a US wholesaler (e.g., Faire) instead. P6 was unable to obtain a sample through Faire because he had not incorporated his business, and eventually decided to abandon selling commemorative knives. Frustrated after the two-day failed attempt to obtain a sample from Faire, he told Mira, \textit{``I'm unsure of what I'm doing and the last two days we've had working together on this project have left me unsure that I can depend on you blindly.''}

\section{Discussion}

Our study examined what decisions are involved when launching a new e-commerce venture and how entrepreneurs make these decisions with a chatbot co-founder. While we did not directly study systems that autonomously run a business, our findings provide a basis for reasoning about what greater automation would require. This section refers to our findings in the previous sections to discuss the challenges in automating entrepreneurial decision making during an e-commerce venture launch. We then propose a design space of autonomous e-commerce systems that identifies challenges and research opportunities.

\subsection{Challenges in Automating Entrepreneurial Decision Making}
\label{sec:challenges}

Our findings identify challenges before and after an AI agent makes an entrepreneurial decision. Before deciding, an AI agent needs access to the knowledge and resources on which the decision depends. Such knowledge or resources might be missing from the conversation context (Sec.~\ref{sec:limit-phy} -~\ref{sec:outside-chat}). After deciding, an autonomous AI agent might execute the decision. The execution could create unintended consequences (Sec.~\ref{sec:reputation-risk} -~\ref{sec:conflicts}).

\subsubsection{Limited Physical Understanding}
\label{sec:limit-phy}

From Section~\ref{sec:physical-exp}, we learnt that some decisions depended on bodily and sensory experience in the physical world. For example, P8 audited the product samples, determined that a crochet kit felt cheap, and decided not to sell it. An AI agent deciding whether to sell the crochet kit could look at images online. However, it might not be able to tell that the product felt cheap.

Alternatively, the AI agent could hire a human to do physical work (e.g., product inspection) for it. Multiple crowdsourced marketplaces (e.g.,~\cite{rent1, rent2}) have been developed for this purpose. After a human inspects a product, they can provide a textual review to the agent. However, reading reviews could be quite different from the sensory experience on which a decision is based, much as reading online reviews differs from tasting a restaurant's food ourselves.

This conclusion echoes the findings from Hou et al.~\cite{beyond-desk}. They studied scientists who conducted embodied physical labor in labs and field sites and found that a lack of tacit physical knowledge is a challenge in using AI for scientific discovery.

\subsubsection{Lacking Social Capital}
\label{sec:social-capital}

From Section~\ref{sec:inform-social-capital}, we learnt that social capital could open opportunities and make certain decisions possible. P14 already knew a supplier through her previous wall-art business, and this enabled her to pursue an opportunity selling high-end silk bandanas.

Consider an AI agent running a business completely autonomously. Building a successful business today still depends on cultivating relationships with stakeholders. AI agents can search for suppliers and send outreach emails, but building trust requires more than that. As a result, when deciding what to sell, the set of opportunities available to the agent may differ from the set available to an entrepreneur with established social capital.

\subsubsection{Lacking Social Participation}
\label{sec:social-part}

From Section~\ref{sec:social-understanding}, we learnt that some decisions were grounded in participation in social groups. For example, P13 knew about how to resonate with mothers since she was a mother herself. This understanding informed judgments about which products, messages, and visual styles felt appropriate for the audience. Similarly, from Section~\ref{sec:social-physical}, P6 declined Mira's recommendations to find Chinese manufacturers after actually interacting with these manufacturers.

An agent may retrieve large amounts of information about mothers and Chinese manufacturers. However, retrieving more information is not necessarily equivalent to participating in these social environments. Some knowledge is acquired through repeated social interactions with other people. Lacking the experience of participating in the social world, an agent could make choices that seem subtly off.

Tacit knowledge researchers often describe this as a ``socialization problem'': some forms of knowledge are learnt by participating in a social group and could be hard to fully express in text~\cite{tacit}. We do not argue that an AI agent can never make socially appropriate judgments. However, retrieving more data alone may not fully substitute for the socially situated understanding on which some decisions depend.

\subsubsection{Missing Information About Entrepreneur's Background}
\label{sec:missing-background}

Prior work has identified repetitive, tedious, and low-value activities as natural candidates for automation~\cite{meaningless, future-of-work}. From Section~\ref{sec:delegate}, we learnt that participants delegated decisions when they lacked relevant knowledge and when they had no strong preference about the outcome. Such decisions could also be candidates for greater automation.

To automate these decisions, an AI agent first needs to know what the entrepreneur knows and cares about. For example, knowing that an entrepreneur has limited experience in conversion-rate optimization, the agent can take a more active role in diagnosing conversion bottlenecks. However, the agent might lack information about the entrepreneur's knowledge and preferences.

\subsubsection{Missing Information About Business Activities Outside of Chat}
\label{sec:outside-chat}

From Section~\ref{sec:ai-passive}, we learnt that participants often made decisions outside the conversation. An implication is that the context of an AI agent could easily be stale. With a stale context, the agent might decide to perform certain actions that are no longer relevant. For example, from Section~\ref{sec:ai-passive}, Mira proposed to verify conversion tracking, to which P5 responded that it had been done.

\subsubsection{Reputation Risk}
\label{sec:reputation-risk}

After an AI agent makes a decision and acts on it, the execution could create unintended consequences.

Section~\ref{sec:what-decisions} shows that many decisions can shape the reputation of a business: Participants made decisions about brand names and About Us pages (Sec.~\ref{sec:brand-decision}); they regularly created advertisements and public-facing social-media content to acquire customers (Sec.~\ref{sec:market-decision}).

An AI agent can perform these activities autonomously without seeking approval from the entrepreneur. For example, it can write a founder's note and post it to the storefront. It can generate videos and post them to Instagram every day without approval.

During the interviews, some participants shared concerns about risking reputations when an agent automatically executes decisions, particularly for founder-focused businesses: \textit{``If it's a founder-forward brand, that's like your reputation that's on the line [...] When you're the face of the company, your reputation is of course at risk [...] In cancel culture, it's like I post one wrong thing and then your brand is done''} (P2).

\subsubsection{Financial Risk}
\label{sec:financial-risk}

Section~\ref{sec:what-decisions} shows that many stages of launching an e-commerce venture involve financial decisions: Many participants launched paid marketing campaigns for customer acquisition, requiring decisions about advertising budgets (Sec~\ref{sec:market-decision}); participants decided on product prices and shipping costs (Sec~\ref{sec:price-decision}).

An autonomous agent could make these decisions and execute them directly if it had access to the entrepreneur's advertising accounts and payment methods. It could automatically change prices and shipping costs and could adjust how much to spend on advertising per day.

During the interviews, some participants expressed concerns about an AI spending money on the entrepreneur's behalf. For example, P12 worried that an inexperienced entrepreneur could give an agent a \$500 weekly budget without realizing that it might \textit{``blow all \$500 in the first day and not make a sale.''} He concluded that \textit{``there needs to be guardrails in place.''}

\subsubsection{Conflicts in Preferences and Values}
\label{sec:conflicts}

From Section~\ref{sec:value-decision}, we learnt that participants brought preferences and values in decision making. From Section~\ref{sec:preference-value}, these preferences and values could become a basis for rejecting Mira's recommendations. For example, P6 was unwilling to sell gray-market products involving health, medical, pets, or elderly people, and rejected some suggestions from Mira.

This creates a challenge for autonomous decision making. Suppose an agent identifies a gray-market healthcare product as commercially attractive and autonomously adds it to the storefront. This could directly violate the entrepreneur's values not to sell these products.

\subsection{A Design Space of Autonomous E-Commerce Systems}

\begin{figure}[h]
    \centering
    \includegraphics[width=\columnwidth]{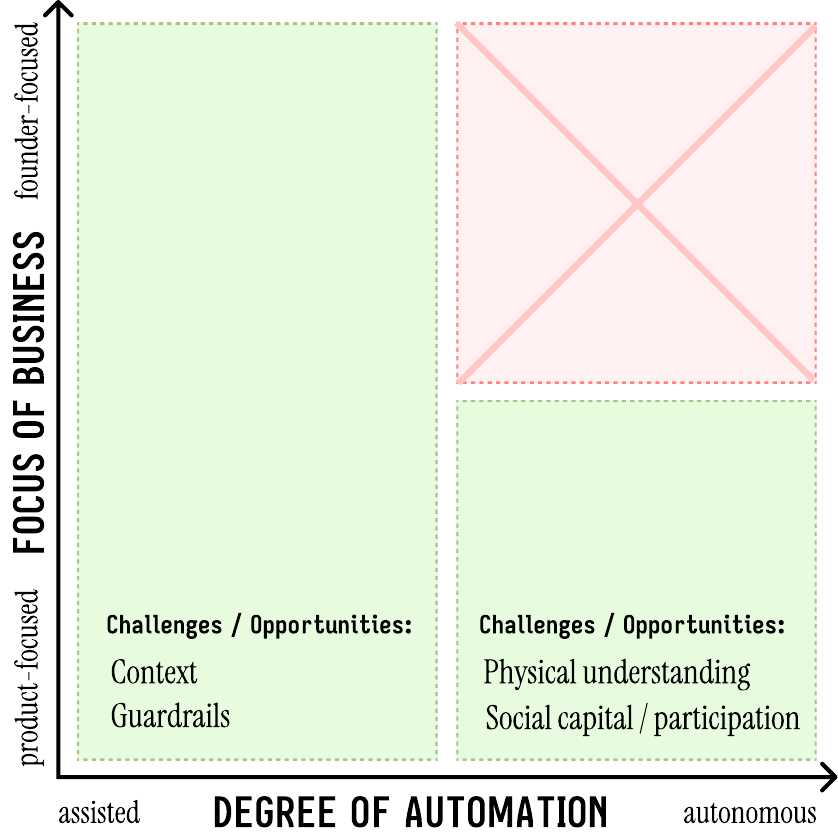}
    \caption{Design space of autonomous e-commerce systems along two dimensions: degree of automation and focus of business. Fully autonomous founder-focused systems could be problematic since the business is tied to the founder’s self-expression, and reputation. Autonomous product-focused systems require physical understanding and mechanisms for developing social capital and participation. Assisted systems face challenges around maintaining context and establishing guardrails.}
    \Description{A two-dimensional design space for autonomous e-commerce systems. The horizontal axis represents degree of automation, ranging from assisted on the left to autonomous on the right. The vertical axis represents focus of business, ranging from product-focused at the bottom to founder-focused at the top. The assisted region on the left highlights context and guardrails as challenges and opportunities. The autonomous product-focused region at the bottom right highlights physical understanding and social capital or participation. The autonomous founder-focused region at the top right is shaded red and crossed out, indicating that full autonomy is particularly problematic for founder-focused businesses.}
    \label{2d}
\end{figure}

The preceding challenges motivate a design space along two dimensions: the degree of automation and the focus of the business (Figure~\ref{2d}). The degree of automation ranges from assisted to autonomous. Assisted systems (e.g.,~\cite{runcommerce, runnerai, storeclaw, sellerai, genstore}) may perform long-running tasks. These tasks are initiated by the entrepreneur through prompts or scheduled tasks. The system may seek approval before consequential actions. Fully autonomous systems (e.g., Polsia~\cite{polsia}) can run an e-commerce business autonomously. They can execute actions on an ongoing basis without requiring explicit instructions or approval for each decision.

The second dimension ranges from founder-focused to product-focused businesses (see Sec.~\ref{sec:bus-focus}). A founder-focused business aims to cultivate a connection with customers by telling the founder’s story. The store and product niche are built on the founder’s identity and past experience. A product-focused business, on the other hand, is more profit-driven and aims to provide value to customers through the products. Founder-focused to product-focused businesses exist on a continuum: a founder-focused business can still be motivated by making a profit, while a product-focused business might still be built on the founder's personal experiences.

\subsubsection{Founder-Focused and Autonomous}

Building a founder-focused business can be a process of self-expression. P8 built her store around her therapist identity and imbued the store design with her unique quirky aesthetics. During the interview, she said that brand identity and individuality was important to her and she did not want to delegate such decisions to AI: \textit{``for decisions that have to do with the brand identity [...] If you're a business owner that actually cares about the product you're selling, you're not going to want an AI to not have your consent about what it's doing before it does it [...] If it's something that you're actually interested in then that's where the brand identity and individuality becomes important.''} Similar to drawing a picture, an entrepreneur may value participating in the process rather than only receiving the finished product. Completely automating this process could remove something the entrepreneur values even if the resulting business is commercially successful.

Automation can also be riskier for founder-focused businesses because actions taken by the agent can be attributed to the entrepreneur personally. An autonomous agent could use information from the entrepreneur's profile to write a founder's note, generate images or videos using the founder's face or post regularly on social media in the founder's voice without approval. Like P2 suggested in Section~\ref{sec:reputation-risk}, such actions could put the founder's reputation at risk.

\subsubsection{Product-Focused and Autonomous}

Consider an AI agent that autonomously decides what to sell, builds the store, and reaches out to customers from day 1. Since the agent automates everything, this will hardly be a process of self-expression for the human founder and lack of participation might not be a concern. This venture is also not tied to the human founder’s identity and hence, reputation risk will be minimal. Yet, the AI agent will experience challenges as it launches the venture.

It has limited access to physical information and this limits its capability to make correct judgments (Sec.~\ref{sec:limit-phy}). It also does not participate in the social world. Section~\ref{sec:social-capital} shows that understanding a commercial environment to make the right call can require actually participating in it. Future research will develop mechanisms for obtaining information grounded in the physical and social world.

AI agents also lack social capital (e.g., trust from suppliers) and this limits the opportunities it has (e.g., what products to sell) when launching an e-commerce venture (Sec.~\ref{sec:social-part}). In human society, entrepreneurs cultivate trust over time by repeatedly talking to people and meeting them in person. An autonomous agent may not build relationships in the same way as a human. It may need some alternative way to become trusted by stakeholders (e.g., suppliers) which can be an avenue for future research.

\subsubsection{Assisted}

An assisted AI agent enables the entrepreneur and itself contributes what they do best. The entrepreneur can make decisions after interacting with the physical and social world. They can build trust with stakeholders through interpersonal interactions to create business opportunities. The assisted AI agent can perform long-running tasks for repetitive and mundane operations initiated by user prompts or scheduled tasks. However, Section~\ref{sec:challenges} identifies two forms of automation challenges: missing context and unintended consequences.

First, the AI agent may lack context such as the entrepreneur's knowledge and preferences (Sec.~\ref{sec:missing-background}) and business activities outside of the chat (Sec.~\ref{sec:outside-chat}) when making a decision. To address missing context, we could design agents to proactively elicit context and preserve what they learn. In AI e-commerce platforms, users can operate on their store through a chat interface. Knowledge elicited from one store could be shared across multiple stores. For instance, one agent in a store may learn that certain health-related claims can trigger Google Merchant Center compliance problems. It could save that lesson to a shared skill file. Agents supporting other stores could then avoid similar language.

Second, while assisted AI agents perform long-running tasks only when they were instructed to, it may not seek approval for executing all decisions when performing these tasks. For example, in Claude Code’s auto mode~\cite{auto-mode}, the agent can operate on code and make changes to the local file system once the user initiates a long-running task. To avoid the unintended consequences discussed in Section~\ref{sec:reputation-risk} -~\ref{sec:conflicts}, there should be guardrails to control the executions.

One design direction is a risk-assessment layer between an agent's decision and its execution. Before acting on a decision, this layer could consider reputation risk (Sec.~\ref{sec:reputation-risk}), financial risk (Sec.~\ref{sec:financial-risk}), and potential conflicts in preferences and values (Sec.~\ref{sec:conflicts}). The risk assessment could be based on whether the business is founder- or product-focused. For example, after drafting a social-media post for a founder-focused business, the agent could recognize the higher reputation risk. With the risk assessment, the agent can seek approval from the entrepreneur for high-stake actions.

\subsection{Study Limitations}

Our study focuses on the launch of new e-commerce ventures. We observed decisions around sourcing, market positioning, storefront construction, and initial customer acquisition more often than decisions associated with mature businesses, such as customer retention, inventory forecasting, hiring, and organizational management. Future work should examine how entrepreneurs collaborate with AI after a venture matures.

Although the study spanned 90 days, this remains short relative to a business lifecycle and to longitudinal studies lasting a year or longer (e.g.,~\cite{novice_serial_para, en_planning}). Extending our study would increase participant burden and dropout risk~\cite{diary-method}. The tradeoff is that our design captured fine-grained interactions with Mira and reflections as decisions unfolded.

\section{Conclusion}

We presented a 90-day diary study of 15 experienced e-commerce entrepreneurs launching new ventures with an AI co-founder. Our findings characterize the decisions entrepreneurs made, what informed those decisions, when they retained or delegated decision authority, and how decision-making work was divided between entrepreneur and AI. Building on these findings, we proposed a design space of autonomous e-commerce systems along two dimensions: degree of automation and focus of business. The design space highlights challenges and research opportunities across founder-focused vs product-focused ventures, and across autonomous vs assisted systems. As AI agents increasingly move from providing recommendations to acting on people's behalf, a broader design question is not simply what tasks agents are capable of automating, but when people should delegate their decision authority and what activities people may want to perform themselves. Our work aims to provide insights to these questions in the context of entrepreneurship.

\section*{Ethics Statement}

This study involved real commercial activities: participants launched storefronts, ran paid advertising, and in some cases sold products in health, wellness, or privacy-related categories. These activities created potential risks to consumers beyond the study participants. We considered these risks to be limited. First, storefront and advertising platforms such as Shopify, Meta, and Google impose policies restricting prohibited products and misleading or unsupported claims. Second, participants were experienced e-commerce operators who remained responsible for all commercial actions they took. The study protocol was reviewed and approved by an independent IRB.

\bibliographystyle{ACM-Reference-Format}
\bibliography{reference}

@String{Computing = "Computing" }

@misc{uscensus_ecommerce_2026,
  author       = {{U.S. Census Bureau}},
  title        = {Quarterly Retail E-Commerce Sales},
  year         = {2026},
  url          = {https://www.census.gov/retail/eCommerce.html},
  note         = {Accessed: September 1, 2026}
}

@misc{shopify_ai_trends_2025,
  author       = {{Shopify}},
  title        = {AI Trends in Ecommerce},
  year         = {2025},
  url          = {https://www.shopify.com/sg/blog/ai-trends},
  note         = {Accessed: September 1, 2026}
}

@misc{anthropic_claude_projects,
  author       = {{Anthropic}},
  title        = {Organize your work with {Claude Projects}},
  year         = {2024},
  url          = {https://www.anthropic.com/news/projects},
  note         = {Accessed: September 1, 2026}
}

@misc{openai_chatgpt_projects,
  author       = {{OpenAI}},
  title        = {{ChatGPT Projects}},
  year         = {2024},
  url          = {https://chatgpt.com/projects},
  note         = {Accessed: September 1, 2026}
}

@misc{polsia,
  author       = {{Polsia}},
  title        = {Polsia: Autonomous E-commerce},
  year         = {2026},
  url          = {https://polsia.com/},
  note         = {Accessed: September 1, 2026}
}

@misc{runnerai,
  author       = {{Runner AI}},
  title        = {Your E-Commerce Built By Runner AI},
  year         = {2026},
  url          = {https://www.runnerai.com/},
  note         = {Accessed: September 1, 2026}
}

@misc{storeclaw,
  author       = {{Storeclaw}},
  title        = {Storeclaw},
  year         = {2026},
  url          = {https://storeclaw.com/},
  note         = {Accessed: September 1, 2026}
}

@misc{genstore,
  author       = {{Genstore}},
  title        = {Genstore},
  year         = {2026},
  url          = {https://genstore.ai/},
  note         = {Accessed: September 1, 2026}
}

@misc{sellerai,
  author       = {{SellerAI}},
  title        = {SellerAI},
  year         = {2026},
  url          = {https://sellerai.com/},
  note         = {Accessed: September 1, 2026}
}

@misc{polsia_funding_2026,
  author       = {{AIN.ua}},
  title        = {AI startup Polsia with no employees raised \$30M in funding},
  year         = {2026},
  url          = {https://en.ain.ua/2026/05/25/ai-startup-polsia-with-no-employees-raised-30m-in-funding/},
  note         = {Accessed: September 1, 2026}
}

@misc{runcommerce,
  author       = {{RunCommerce}},
  title        = {RunCommerce | The AI Operating System for eCommerce},
  year         = {2026},
  url          = {https://runcommerce.ai/},
  note         = {Accessed: September 1, 2026}
}

@misc{trustpilot_polsia,
  author       = {{Trustpilot}},
  title        = {Polsia Reviews - Trustpilot},
  year         = {2026},
  url          = {https://www.trustpilot.com/review/polsia.com},
  note         = {Accessed: September 1, 2026}
}

@misc{rent1,
  author       = {{RentAHuman}},
  title        = {RentAHuman: Hire humans for any task},
  year         = {2026},
  url          = {https://rentahuman.ai},
  note         = {Accessed: September 1, 2026}
}

@misc{rent2,
  author       = {{Hire a Human}},
  title        = {Hire a Human | AI-Powered Freelance Marketplace – Hire Real Humans for Any Task},
  year         = {2026},
  url          = {https://hire-a-human.ai},
  note         = {Accessed: September 1, 2026}
}

@misc{auto-mode,
  author       = {{Anthropic}},
  title        = {Configure auto mode - Claude Code Docs},
  year         = {2026},
  url          = {https://code.claude.com/docs/en/auto-mode-config},
  note         = {Accessed: September 1, 2026}
}

@inproceedings{more_than_decision_support,
author = {Cao, Yancheng and Ji, Yishu and Fu, Yue and Dharmavaram, Sahiti and Turchioe, Meghan and Benda, Natalie C and Mamykina, Lena and Sun, Yuling and Xu, Xuhai},
title = {More Than Decision Support: Exploring Patients' Longitudinal Usage of Large Language Models in Real-World Healthcare-Seeking Journeys},
year = {2026},
isbn = {9798400722783},
publisher = {Association for Computing Machinery},
address = {New York, NY, USA},
url = {https://doi.org/10.1145/3772318.3791946},
doi = {10.1145/3772318.3791946},
booktitle = {Proceedings of the 2026 CHI Conference on Human Factors in Computing Systems},
articleno = {1098},
numpages = {24},
location = {
},
series = {CHI '26}
}

@article{en_planning,
author = {Honig, Benson and Samuelsson, Mikael},
title = {Planning and the Entrepreneur: A Longitudinal Examination of Nascent Entrepreneurs in Sweden},
journal = {Journal of Small Business Management},
volume = {50},
number = {3},
pages = {365-388},
doi = {https://doi.org/10.1111/j.1540-627X.2012.00357.x},
url = {https://onlinelibrary.wiley.com/doi/abs/10.1111/j.1540-627X.2012.00357.x},
year = {2012}
}

@techreport{beyond_assumption,
  author       = {Campbell, Leah and Knox Clarke, Paul},
  title        = {Beyond Assumptions: How Humanitarians Make Operational Decisions},
  institution  = {ALNAP/ODI},
  year         = {2019},
  month        = {November},
  address      = {London},
  url          = {https://alnap.org/help-library/resources/annex-beyond-assumptions-how-humanitarians-make-operational-decisions/}
}

@inproceedings{text_to_self,
author = {Fu, Yue and Foell, Sami and Xu, Xuhai and Hiniker, Alexis},
title = {From Text to Self: Users’ Perception of AIMC Tools on Interpersonal Communication and Self},
year = {2024},
isbn = {9798400703300},
publisher = {Association for Computing Machinery},
address = {New York, NY, USA},
url = {https://doi.org/10.1145/3613904.3641955},
doi = {10.1145/3613904.3641955},
booktitle = {Proceedings of the 2024 CHI Conference on Human Factors in Computing Systems},
articleno = {977},
numpages = {17},
location = {Honolulu, HI, USA},
series = {CHI '24}
}

@inproceedings{oops,
author = {Oh, Eunseo and Lee, Suyoun and Choi, Jae Young and Park, Soobin and Lim, Youn-kyung},
title = {"Oops! ChatGPT Is Temporarily Unavailable!": A Diary Study on Knowledge Workers’ Experiences of LLM Withdrawal},
year = {2026},
isbn = {9798400722813},
publisher = {Association for Computing Machinery},
address = {New York, NY, USA},
url = {https://doi.org/10.1145/3772363.3798382},
doi = {10.1145/3772363.3798382},
booktitle = {Proceedings of the Extended Abstracts of the 2026 CHI Conference on Human Factors in Computing Systems},
articleno = {27},
numpages = {6},
location = {
},
series = {CHI EA '26}
}

@inproceedings{machine_as_good_as_me,
author = {Kobiella, Charlotte and Flores L{\'o}pez, Yarhy Said and Waltenberger, Franz and Draxler, Fiona and Schmidt, Albrecht},
title = {"If the Machine Is as Good as Me, Then What Use Am I?" – How the Use of ChatGPT Changes Young Professionals' Perception of Productivity and Accomplishment},
year = {2024},
isbn = {9798400703300},
publisher = {Association for Computing Machinery},
address = {New York, NY, USA},
url = {https://doi.org/10.1145/3613904.3641964},
doi = {10.1145/3613904.3641964},
booktitle = {Proceedings of the 2024 CHI Conference on Human Factors in Computing Systems},
articleno = {1018},
numpages = {16},
location = {Honolulu, HI, USA},
series = {CHI '24}
}

@inproceedings{not_just_novelty,
author = {Long, Tao and Gero, Katy Ilonka and Chilton, Lydia B},
title = {Not Just Novelty: A Longitudinal Study on Utility and Customization of an AI Workflow},
year = {2024},
isbn = {9798400705830},
publisher = {Association for Computing Machinery},
address = {New York, NY, USA},
url = {https://doi.org/10.1145/3643834.3661587},
doi = {10.1145/3643834.3661587},
booktitle = {Proceedings of the 2024 ACM Designing Interactive Systems Conference},
pages = {782–803},
numpages = {22},
location = {Copenhagen, Denmark},
series = {DIS '24}
}

@inproceedings{rambler,
author = {Yang, Xuyu and Li, Wengxi and Lee, Matthew G and Li, Zhuoyang and Zamfirescu-Pereira, J.D. and Liu, Can},
title = {Rambler in the Wild: A Diary Study of LLM-Assisted Writing with Speech},
year = {2025},
isbn = {9798400713958},
publisher = {Association for Computing Machinery},
address = {New York, NY, USA},
url = {https://doi.org/10.1145/3706599.3706676},
doi = {10.1145/3706599.3706676},
booktitle = {Proceedings of the Extended Abstracts of the CHI Conference on Human Factors in Computing Systems},
articleno = {691},
numpages = {9},
location = {
},
series = {CHI EA '25}
}

@inproceedings{self_care,
author = {Capel, Tara and Ploderer, Bernd and Bircanin, Filip and Hanmer, Simon and Yates, Jamie Paige and Wang, Jiaxuan and Khor, Kai Ling and Leong, Tuck Wah and Wadley, Greg and Newcomb, Michelle},
title = {Studying Self-Care with Generative AI Tools: Lessons for Design},
year = {2024},
isbn = {9798400705830},
publisher = {Association for Computing Machinery},
address = {New York, NY, USA},
url = {https://doi.org/10.1145/3643834.3661614},
doi = {10.1145/3643834.3661614},
booktitle = {Proceedings of the 2024 ACM Designing Interactive Systems Conference},
pages = {1620–1637},
numpages = {18},
location = {Copenhagen, Denmark},
series = {DIS '24}
}

@inproceedings{dear_diary,
author = {Butler, Jenna and Suh, Jina and Haniyur, Sankeerti and Hadley, Constance},
title = {Dear Diary: A Randomized Controlled Trial of Generative AI Coding Tools in the Workplace},
year = {2025},
publisher = {IEEE Press},
url = {https://doi.org/10.1109/ICSE-SEIP66354.2025.00034},
doi = {10.1109/ICSE-SEIP66354.2025.00034},
booktitle = {2025 IEEE/ACM 47th International Conference on Software Engineering: Software Engineering in Practice (ICSE-SEIP)},
pages = {319–329},
numpages = {11},
location = {Ottawa, ON, Canada}
}

@inproceedings{prolonged_llm,
author = {Kobiella, Charlotte and Mitrevska, Teodora and Schmidt, Albrecht and Draxler, Fiona},
title = {When Efficiency Meets Fulfillment: Understanding Long-Term LLM Integration in Knowledge Work},
year = {2025},
isbn = {9798400713842},
publisher = {Association for Computing Machinery},
address = {New York, NY, USA},
url = {https://doi.org/10.1145/3729176.3729180},
doi = {10.1145/3729176.3729180},
booktitle = {Proceedings of the 4th Annual Symposium on Human-Computer Interaction for Work},
articleno = {12},
numpages = {15},
location = {
},
series = {CHIWORK '25}
}

@inproceedings{music_recom,
author = {Yun, Sojeong and Lim, Youn-kyung},
title = {User Experience with LLM-Powered Conversational Recommendation Systems: A Case of Music Recommendation},
year = {2025},
isbn = {9798400713941},
publisher = {Association for Computing Machinery},
address = {New York, NY, USA},
url = {https://doi.org/10.1145/3706598.3713347},
doi = {10.1145/3706598.3713347},
booktitle = {Proceedings of the 2025 CHI Conference on Human Factors in Computing Systems},
articleno = {898},
numpages = {15},
location = {
},
series = {CHI '25}
}

@inproceedings{trip_planner,
author = {Zhang, Lanyun and Sun, Xu},
title = {Designing a Trip Planner Application for Groups: Exploring Group Tourists? Trip Planning Requirements},
year = {2016},
isbn = {9781450340823},
publisher = {Association for Computing Machinery},
address = {New York, NY, USA},
url = {https://doi.org/10.1145/2851581.2892301},
doi = {10.1145/2851581.2892301},
booktitle = {Proceedings of the 2016 CHI Conference Extended Abstracts on Human Factors in Computing Systems},
pages = {1329–1336},
numpages = {8},
location = {San Jose, California, USA},
series = {CHI EA '16}
}

@inproceedings{social_recommendations,
author = {Zhang, Zhirun and Jin, Yucheng and Chen, Li},
title = {A Diary Study of Social Explanations for Recommendations in Daily Life},
year = {2022},
isbn = {9781450392327},
publisher = {Association for Computing Machinery},
address = {New York, NY, USA},
url = {https://doi.org/10.1145/3511047.3537681},
doi = {10.1145/3511047.3537681},
booktitle = {Adjunct Proceedings of the 30th ACM Conference on User Modeling, Adaptation and Personalization},
pages = {200–208},
numpages = {9},
location = {Barcelona, Spain},
series = {UMAP '22 Adjunct}
}

@article{meeting,
author = {Lawless, Connor and Schoeffer, Jakob and Le, Lindy and Rowan, Kael and Sen, Shilad and St. Hill, Cristina and Suh, Jina and Sarrafzadeh, Bahareh},
title = {“I Want It That Way”: Enabling Interactive Decision Support Using Large Language Models and Constraint Programming},
year = {2024},
issue_date = {September 2024},
publisher = {Association for Computing Machinery},
address = {New York, NY, USA},
volume = {14},
number = {3},
issn = {2160-6455},
url = {https://doi.org/10.1145/3685053},
doi = {10.1145/3685053},
journal = {ACM Trans. Interact. Intell. Syst.},
month = sep,
articleno = {22},
numpages = {33}
}

@article{work_life_conflict,
    author = {Radcliffe, Laura S.},
    title = {Qualitative Diaries: Uncovering the Complexities of Work‐Life Decision‐Making},
    journal = {Qualitative Research in Organizations and Management: An International Journal},
    volume = {8},
    number = {2},
    pages = {163-180},
    year = {2013},
    month = {08},
    issn = {1746-5648},
    doi = {10.1108/QROM-04-2012-1058},
    url = {https://doi.org/10.1108/QROM-04-2012-1058},
}

@article{intuitive_and_good,
author = {Thea Zander-Schellenberg and Carina Remmers and Johannes Zimmermann and Stefan Thommen and Roselind Lieb},
title = {It Was Intuitive, and It Felt Good: A Daily Diary Study on How People Feel When Making Decisions},
journal = {Cognition and Emotion},
volume = {33},
number = {7},
pages = {1505--1513},
year = {2019},
publisher = {Routledge},
doi = {10.1080/02699931.2019.1570914},
note ={PMID: 30688133},
URL = { https://doi.org/10.1080/02699931.2019.1570914},
}

@article{oil_and_gas,
title = {How Do Middle Managers Really Make Decisions Within the Oil and Gas Industry?},
journal = {Safety Science},
volume = {139},
pages = {105199},
year = {2021},
issn = {0925-7535},
doi = {https://doi.org/10.1016/j.ssci.2021.105199},
url = {https://www.sciencedirect.com/science/article/pii/S0925753521000448},
author = {Zahra Rezvani and Patrick Hudson}
}

@article{ambulance,
             doi = {10.3310/hsdr02560},
           title = {A Qualitative Study of Decision-Making and Safety in Ambulance Service Transitions},
           month = {December},
           pages = {1--138},
       publisher = {NIHR Health Technology Assessment Programme},
          volume = {2},
         journal = {Health Services and Delivery Research},
          number = {56},
            year = {2014},
          author = {O'Hara, R. and Johnson, M. and Hirst, E. and Weyman, A. and Shaw, D. and Mortimer, P. and Newman, C. and Storey, M. and Turner, J. and Mason, S. and Quinn, T. and Shewan, J. and Siriwardena, A. N.},
             url = {https://doi.org/10.3310/hsdr02560},
            issn = {2050-4349}
}

@article{presenteeism,
author = {Zara Whysall and Maria Karanika-Murray and Huijun Chen and Michael Hewitt},
title = {The Decision-Making Process of Presenteeism – A Diary Study},
journal = {European Journal of Work and Organizational Psychology},
volume = {35},
number = {2},
pages = {201--225},
year = {2026},
publisher = {Routledge},
doi = {10.1080/1359432X.2025.2570419},
URL = {https://doi.org/10.1080/1359432X.2025.2570419},
}

@article{icu,
  title        = {Managing Daily Intensive Care Activities: An Observational Study Concerning Ad Hoc Decision Making of Charge Nurses and Intensivists},
  author       = {Lundgr{\'e}n-Laine, Helj{\"a} and Kontio, Elina and Perttil{\"a}, Juha and Korvenranta, Heikki and Forsstr{\"o}m, Jari and Salanter{\"a}, Sanna},
  journal      = {Critical Care},
  volume       = {15},
  number       = {4},
  pages        = {R188},
  year         = {2011},
  publisher    = {BioMed Central},
  doi          = {10.1186/cc10341},
  url          = {https://pmc.ncbi.nlm.nih.gov/articles/PMC3387631/}
}

@article{fire,
  title        = {An Investigation of Operational Decision Making in Situ: Incident Command in the U.K. Fire and Rescue Service},
  author       = {Cohen-Hatton, Sabrina R. and Butler, Philip C. and Honey, Robert C.},
  journal      = {Human Factors},
  volume       = {57},
  number       = {5},
  pages        = {793--804},
  year         = {2015},
  month        = {August},
  publisher    = {SAGE Publications},
  doi          = {10.1177/0018720815578266},
  url          = {https://pubmed.ncbi.nlm.nih.gov/25875155/}
}

@article{urgent_care,
  title        = {Expert Decision-Making in Clinicians: An Auto-Analytic Ethnographic Study of Operational Decision-Making in Urgent Care},
  author       = {Irvine, Nicola and Van Der Meer, Robert and Megiddo, Itamar},
  journal      = {PLOS ONE},
  volume       = {20},
  pages        = {e0311748},
  year         = {2025},
  publisher    = {Public Library of Science (PLoS)},
  doi          = {10.1371/journal.pone.0311748},
  url          = {https://pmc.ncbi.nlm.nih.gov/articles/PMC11753633/}
}

@article{dementia,
  title        = {Knowledge Exchanges and Decision-Making Within Hospital Dementia Care Triads: An Ethnographic Study},
  author       = {Kelley, Rachael and Godfrey, Mary and Young, John},
  journal      = {The Gerontologist},
  volume       = {61},
  number       = {6},
  pages        = {954--964},
  year         = {2021},
  month        = {August},
  publisher    = {Oxford University Press},
  doi          = {10.1093/geront/gnaa216},
  url          = {https://pubmed.ncbi.nlm.nih.gov/33598713/}
}

@article{lawyer,
author = {Laura Angioletti and Simone Greco and Michela Balconi},
title = {Self(ie) Mapping the Relevance of Professional Daily Decision-Making Process by Lawyers},
journal = {International Journal of the Legal Profession},
volume = {30},
number = {2},
pages = {163--177},
year = {2023},
publisher = {Routledge},
doi = {10.1080/09695958.2023.2168673},
URL = {https://doi.org/10.1080/09695958.2023.2168673},
}

@article{survey1,
  author  = {Curtin, Richard T.},
  title   = {Indicators of Consumer Behavior: The University of Michigan Surveys of Consumers},
  journal = {Public Opinion Quarterly},
  year    = {1982},
  volume  = {46},
  number  = {3},
  pages   = {340--352},
  doi     = {10.1086/268735}
}

@techreport{survey2,
  author      = {Reynolds, Paul D. and White, Sammis B.},
  title       = {Wisconsin's Entrepreneurial Climate Study},
  institution = {Marquette University Center for the Study of Entrepreneurship},
  year        = {1993},
  type        = {Final Report to Wisconsin Housing and Economic Development Authority},
  address     = {Milwaukee, WI},
  doi         = {10.13140/RG.2.2.10149.09444}
}

@incollection{survey3,
  author    = {Reynolds, Paul D.},
  title     = {National Panel Study of U.S. Business Start-Ups: Background and Methodology},
  booktitle = {Databases for the Study of Entrepreneurship},
  series    = {Advances in Entrepreneurship, Firm Emergence and Growth},
  volume    = {4},
  editor    = {Katz, Jerome A.},
  publisher = {JAI Press/Elsevier},
  address   = {Greenwich, CT},
  year      = {2000},
  pages     = {153--227}
}

@article{new_firm_gestation,
title = {New Firm Gestation: Conception, Birth, and Implications for Research},
journal = {Journal of Business Venturing},
volume = {7},
number = {5},
pages = {405-417},
year = {1992},
issn = {0883-9026},
doi = {https://doi.org/10.1016/0883-9026(92)90016-K},
url = {https://www.sciencedirect.com/science/article/pii/088390269290016K},
author = {Paul Reynolds and Brenda Miller}
}

@article{complexity_dynamics,
title = {Complexity Dynamics of Nascent Entrepreneurship},
journal = {Journal of Business Venturing},
volume = {22},
number = {2},
pages = {236-261},
year = {2007},
issn = {0883-9026},
doi = {https://doi.org/10.1016/j.jbusvent.2006.06.001},
url = {https://www.sciencedirect.com/science/article/pii/S0883902606000462},
author = {Benyamin B. Lichtenstein and Nancy M. Carter and Kevin J. Dooley and William B. Gartner}
}

@article{wear_off,
title = {A Temporal Analysis of How Entrepreneurial Goal Intentions, Positive Fantasies, and Action Planning Affect Starting a New Venture and When the Effects Wear Off},
journal = {Journal of Business Venturing},
volume = {29},
number = {6},
pages = {755-772},
year = {2014},
issn = {0883-9026},
doi = {https://doi.org/10.1016/j.jbusvent.2013.09.002},
url = {https://www.sciencedirect.com/science/article/pii/S0883902613000931},
author = {Michael M. Gielnik and Stefanie Barabas and Michael Frese and Rebecca Namatovu-Dawa and Florian A. Scholz and Juliane R. Metzger and Thomas Walter}
}

@misc{university_spin_off, title={The Evolution of Entrepreneurial Competencies: A Longitudinal Study of University Spin-Off Venture Emergence}, url={http://hdl.handle.net/10044/1/17875}, DOI={http://dx.doi.org/10.1111/j.1467-6486.2010.00995.x}, publisher={WILEY-BLACKWELL}, author={Rasmussen, E and Mosey, S and Wright, M}, year={2011}, month={Sep}}

@article{legitimating_first,
title = {Legitimating First: Organizing Activities and the Survival of New Ventures},
journal = {Journal of Business Venturing},
volume = {19},
number = {3},
pages = {385-410},
year = {2004},
note = {Evolutionary approaches to entrepreneurship: Honoring Howard Aldrich},
issn = {0883-9026},
doi = {https://doi.org/10.1016/S0883-9026(03)00037-5},
url = {https://www.sciencedirect.com/science/article/pii/S0883902603000375},
author = {Frédéric Delmar and Scott Shane}
}

@article{novice_serial_para, title={The Business Gestation Process of Novice, Serial, and Parallel Business Founders}, volume={22}, ISSN={1042-2587}, DOI={10.1177/104225879802200405}, journal={Entrepreneurship Theory and Practice}, publisher={SAGE Publications}, author={Gry Agnete Alsos and Lars Kolvereid}, year={1998}, pages={101–114} }

@article{event_sequences,
title = {Exploring Start-Up Event Sequences},
journal = {Journal of Business Venturing},
volume = {11},
number = {3},
pages = {151-166},
year = {1996},
issn = {0883-9026},
doi = {https://doi.org/10.1016/0883-9026(95)00129-8},
url = {https://www.sciencedirect.com/science/article/pii/0883902695001298},
author = {Nancy M. Carter and William B. Gartner and Paul D. Reynolds},
}

@article{temporal_patterns,
title = {Venture Gestation Paths of Nascent Entrepreneurs: Exploring the Temporal Patterns},
journal = {The Journal of High Technology Management Research},
volume = {16},
number = {1},
pages = {1-22},
year = {2005},
issn = {1047-8310},
doi = {https://doi.org/10.1016/j.hitech.2005.06.001},
url = {https://www.sciencedirect.com/science/article/pii/S1047831005000027},
author = {Jianwen Liao and Harold Welsch and Wee-Liang Tan}
}

@article{research_agenda,
title = "Thinking About Entrepreneurial Decision Making: Review and Research Agenda",
author = "Shepherd, Dean A. and Williams, Trenton A. and Holger Patzelt",
year = "2015",
doi = "10.1177/0149206314541153",
language = "English",
volume = "41",
pages = "11--46",
journal = "Journal of Management",
issn = "0149-2063",
publisher = "SAGE Publications Inc.",
number = "1",
}

@article{science,
 ISSN = {00251909, 15265501},
 URL = {https://www.jstor.org/stable/48811833},
 author = {Arnaldo Camuffo and Alessandro Cordova and Alfonso Gambardella and Chiara Spina},
 journal = {Management Science},
 number = {2},
 pages = {pp. 564--586},
 publisher = {INFORMS},
 title = {A Scientific Approach to Entrepreneurial Decision Making: Evidence From a Randomized Control Trial},
 urldate = {2026-08-15},
 volume = {66},
 year = {2020},
 doi = "10.1287/mnsc.2018.3249",
}

@article{new_conceptual,
    author = {De Winnaar, Kaylee and Scholtz, Frances},
    title = {Entrepreneurial Decision-Making: New Conceptual Perspectives},
    journal = {Management Decision},
    volume = {58},
    number = {7},
    pages = {1283-1300},
    year = {2019},
    month = {03},
    issn = {0025-1747},
    doi = {10.1108/MD-11-2017-1152},
    url = {https://doi.org/10.1108/MD-11-2017-1152},
}

@article{effectuation1,
 ISSN = {03637425},
 URL = {http://www.jstor.org/stable/259121},
 author = {Saras D. Sarasvathy},
 journal = {The Academy of Management Review},
 number = {2},
 pages = {243--263},
 publisher = {Academy of Management},
 title = {Causation and Effectuation: Toward a Theoretical Shift from Economic Inevitability to Entrepreneurial Contingency},
 urldate = {2026-08-15},
 volume = {26},
 year = {2001},
 doi = {10.2307/259121}
}

@article{two_stages,
  title        = {Entrepreneurial Action and the Role of Uncertainty in the Theory of the Entrepreneur},
  author       = {McMullen, Jeffery S. and Shepherd, Dean A.},
  journal      = {Academy of Management Review},
  volume       = {31},
  number       = {1},
  pages        = {132--152},
  year         = {2006},
  publisher    = {Academy of Management},
  doi          = {10.5465/amr.2006.19379628},
  url          = {https://journals.aom.org/doi/10.5465/amr.2006.19379628}
}

@article{effectuation2,
title = {Effectual Versus Predictive Logics in Entrepreneurial Decision-Making: Differences Between Experts and Novices},
journal = {Journal of Business Venturing},
volume = {24},
number = {4},
pages = {287-309},
year = {2009},
issn = {0883-9026},
doi = {https://doi.org/10.1016/j.jbusvent.2008.02.002},
url = {https://www.sciencedirect.com/science/article/pii/S088390260800027X},
author = {Nicholas Dew and Stuart Read and Saras D. Sarasvathy and Robert Wiltbank}
}

@article{opportunity_for_me,
author = {Haynie, J. Michael and Shepherd, Dean A. and McMullen, Jeffery S.},
title = {An Opportunity for Me? The Role of Resources in Opportunity Evaluation Decisions},
journal = {Journal of Management Studies},
volume = {46},
number = {3},
pages = {337-361},
doi = {https://doi.org/10.1111/j.1467-6486.2009.00824.x},
url = {https://onlinelibrary.wiley.com/doi/abs/10.1111/j.1467-6486.2009.00824.x},
year = {2009}
}

@article{rule_based_decisions,
author = {Wood, Matthew S. and Williams, David W.},
title = {Opportunity Evaluation as Rule-Based Decision Making},
journal = {Journal of Management Studies},
volume = {51},
number = {4},
pages = {573-602},
doi = {https://doi.org/10.1111/joms.12018},
url = {https://onlinelibrary.wiley.com/doi/abs/10.1111/joms.12018},
year = {2014}
}

@article{deciding_to_persist,
author = {Daniel V. Holland and Dean A. Shepherd},
title ={Deciding to Persist: Adversity, Values, and Entrepreneurs’ Decision Policies},
journal = {Entrepreneurship Theory and Practice},
volume = {37},
number = {2},
pages = {331-358},
year = {2013},
doi = {10.1111/j.1540-6520.2011.00468.x},
URL = {https://doi.org/10.1111/j.1540-6520.2011.00468.x},
}

@article{manager_en_diff,
title = {Differences Between Entrepreneurs and Managers in Large Organizations: Biases and Heuristics in Strategic Decision-Making},
journal = {Journal of Business Venturing},
volume = {12},
number = {1},
pages = {9-30},
year = {1997},
issn = {0883-9026},
doi = {https://doi.org/10.1016/S0883-9026(96)00003-1},
url = {https://www.sciencedirect.com/science/article/pii/S0883902696000031},
author = {Lowell W. Busenitz and Jay B. Barney},
}

@article{ignorance_doubt,
author = {Shepherd, Dean A. and McMullen, Jeffery S. and Jennings, P. Devereaux},
title = {The Formation of Opportunity Beliefs: Overcoming Ignorance and Reducing Doubt},
journal = {Strategic Entrepreneurship Journal},
volume = {1},
number = {1-2},
pages = {75-95},
doi = {https://doi.org/10.1002/sej.3},
url = {https://sms.onlinelibrary.wiley.com/doi/abs/10.1002/sej.3},
year = {2007}
}

@article{online_community,
author = {Autio, Erkko and Dahlander, Linus and Frederiksen, Lars},
title = {Information Exposure, Opportunity Evaluation, and Entrepreneurial Action: An Investigation of an Online User Community},
journal = {Academy of Management Journal},
volume = {56},
number = {5},
pages = {1348-1371},
year = {2013},
doi = {10.5465/amj.2010.0328},
URL = {https://doi.org/10.5465/amj.2010.0328},
}

@article{theme1,
title = {Using Thematic Analysis in Qualitative Research},
journal = {Journal of Medicine, Surgery, and Public Health},
volume = {6},
pages = {100198},
year = {2025},
issn = {2949-916X},
doi = {https://doi.org/10.1016/j.glmedi.2025.100198},
url = {https://www.sciencedirect.com/science/article/pii/S2949916X25000222},
author = {Sirwan Khalid Ahmed and Ribwar Arsalan Mohammed and Abdulqadir J. Nashwan and Radhwan Hussein Ibrahim and Araz Qadir Abdalla and Barzan Mohammed {M. Ameen} and Renas Mohammed Khdhir},
}

@article{theme2,
author = {McDonald, Nora and Schoenebeck, Sarita and Forte, Andrea},
title = {Reliability and Inter-rater Reliability in Qualitative Research: Norms and Guidelines for CSCW and HCI Practice},
year = {2019},
issue_date = {November 2019},
publisher = {Association for Computing Machinery},
address = {New York, NY, USA},
volume = {3},
number = {CSCW},
url = {https://doi.org/10.1145/3359174},
doi = {10.1145/3359174},
journal = {Proc. ACM Hum.-Comput. Interact.},
month = nov,
articleno = {72},
numpages = {23}
}

@inproceedings{probe,
author = {Hutchinson, Hilary and Mackay, Wendy and Westerlund, Bo and Bederson, Benjamin B. and Druin, Allison and Plaisant, Catherine and Beaudouin-Lafon, Michel and Conversy, St{\'e}phane and Evans, Helen and Hansen, Heiko and Roussel, Nicolas and Eiderb{\"a}ck, Bj{\"o}rn},
title = {Technology Probes: Inspiring Design for and With Families},
year = {2003},
isbn = {1581136307},
publisher = {Association for Computing Machinery},
address = {New York, NY, USA},
url = {https://doi.org/10.1145/642611.642616},
doi = {10.1145/642611.642616},
booktitle = {Proceedings of the SIGCHI Conference on Human Factors in Computing Systems},
pages = {17–24},
numpages = {8},
location = {Ft. Lauderdale, Florida, USA},
series = {CHI '03}
}

@article{knowing-without-why,
title = "Investigating Human Intuition: Knowing Without Knowing Why",
author = "GL Claxton",
year = "1998",
language = "English",
volume = "11,5",
pages = "217 -- 220",
journal = "Psychologist",
issn = "2398-1598",
publisher = "British Psychological Society",
}

@book{gut-feelings,
  author    = {Gigerenzer, Gerd},
  title     = {Gut Feelings: The Intelligence of the Unconscious},
  publisher = {Viking},
  year      = {2007}
}

@inproceedings{beyond-desk,
author = {Hou, Irene and Qin, Alexander and Cheng, Lauren and Guo, Philip},
title = {Beyond the Desk: Barriers and Future Opportunities for AI to Assist Scientists in Embodied Physical Tasks},
year = {2026},
isbn = {9798400722783},
publisher = {Association for Computing Machinery},
address = {New York, NY, USA},
url = {https://doi.org/10.1145/3772318.3791093},
doi = {10.1145/3772318.3791093},
booktitle = {Proceedings of the 2026 CHI Conference on Human Factors in Computing Systems},
articleno = {1174},
numpages = {16},
location = {
},
series = {CHI '26}
}

@book{tacit,
  title     = {Tacit and Explicit Knowledge},
  author    = {Collins, Harry},
  year      = {2010},
  publisher = {University of Chicago Press},
  address   = {Chicago}
}

@book{diary-method,
  title     = {Diary Methods: Understanding Qualitative Research},
  author    = {Hyers, Lauri L.},
  year      = {2018},
  publisher = {Oxford University Press},
  address   = {New York}
}

@misc{future-of-work,
      title={Future of Work with AI Agents: Auditing Automation and Augmentation Potential across the U.S. Workforce}, 
      author={Yijia Shao and Humishka Zope and Yucheng Jiang and Jiaxin Pei and David Nguyen and Erik Brynjolfsson and Diyi Yang},
      year={2026},
      eprint={2506.06576},
      archivePrefix={arXiv},
      primaryClass={cs.CY},
      url={https://arxiv.org/abs/2506.06576}, 
}

@inproceedings{meaningless,
author = {Ghia, Davide and Ranjit, Jaspreet and Cerquitelli, Tania and Quercia, Daniele},
title = {Will AI Agents Free Us From Meaningless Work? A Human-Centered Analysis},
year = {2026},
isbn = {9798400725982},
publisher = {Association for Computing Machinery},
address = {New York, NY, USA},
url = {https://doi.org/10.1145/3805029.3818299},
doi = {10.1145/3805029.3818299},
booktitle = {Adjunct Proceedings of the 5th Annual Symposium on Human-Computer Interaction for Work},
articleno = {13},
numpages = {5},
location = {
},
series = {CHIWORK Adjunct '26}
}

\end{document}